\documentclass[12pt,a4paper]{article}

\usepackage[a4paper, margin=1in]{geometry}
\usepackage{setspace}
\usepackage{amsmath}
\usepackage{newtxtext}
\usepackage{newtxmath}

\usepackage[mathlines]{lineno}

\usepackage{graphicx}
\graphicspath{{fig/}{./}}
\usepackage{booktabs}
\usepackage{threeparttable}
\usepackage{makecell}
\usepackage{enumitem}

\usepackage{authblk}
\usepackage{cite}

\usepackage[colorlinks=true,
linkcolor=blue,
citecolor=blue,
urlcolor=blue]{hyperref}

\title{\textbf{Development of a Monte Carlo Code for Simulating Muon-Catalyzed Fusion of Deuterium and Tritium}}

\author[1,2]{Shixin Fu}
\author[1,2,3]{Rong Wang\thanks{Corresponding author. E-mail: rwang@impcas.ac.cn}}
\author[1,2]{Xurong Chen\thanks{Corresponding author. E-mail: xchen@impcas.ac.cn}}

\affil[1]{Institute of Modern Physics, Chinese Academy of Sciences, Lanzhou 730000, China}
\affil[2]{School of Nuclear Science and Technology, University of Chinese Academy of Sciences, Beijing 100049, China}
\affil[3]{Advanced Energy Science and Technology Guangdong Laboratory, Huizhou 516007, China}

\date{}

\begin{document}

%%\linenumbers
        
\maketitle
	
\begin{abstract}
We have developed a microscopic Monte Carlo code within the Geant4 toolkit to simulate muon-catalyzed fusion ($\mu$CF) in deuterium-tritium mixtures without relying on Maxwellian rate-equation approximations. Using energy- and spin-dependent cross sections, the model tracks individual muonic atoms from post-cascade initialization through elastic moderation, hyperfine transitions, isotopic transfer, resonant $dt\mu$ formation, and nuclear fusion. After benchmarking against experimental cycling rates at $550\,\mathrm{K}$ and $800\,\mathrm{K}$, we present predictions of the cycling rate and fusion-neutron yield for future experimental verifications at temperatures up to $1200\,\mathrm{K}$ and densities up to 2 LHD, using the simplifying assumption that the muonic atoms are in kinetic thermal equilibrium. We further investigate non-equilibrium kinetics at $T = 1000\,\mathrm{K}$ and $\phi = 1.0\,\mathrm{LHD}$, and find that non-equilibrium effects substantially enhance the cycling rate relative to the thermal-equilibrium treatment. 
\end{abstract}
	
\vspace{0.5em}

%%%%%%%%%%%%%%%%%%%%%%%%%%%%%%%%%%%%%%%%%%%%%%%%%%%%%%%%%%%%%%%%%%%%%
\section{Introduction}\label{sec:intro}
%%%%%%%%%%%%%%%%%%%%%%%%%%%%%%%%%%%%%%%%%%%%%%%%%%%%%%%%%%%%%%%%%%%%%
    
Muon-catalyzed fusion ($\mu$CF) enables nuclear fusion of light elements at temperatures orders of magnitude lower than those required for thermonuclear plasmas. When a negative muon ($\mu^-$, $m_\mu \approx 207\,m_e$) replaces an atomic electron in a hydrogen-isotope mixture, the heavy muon screens the nuclear Coulomb repulsion and reduces the equilibrium internuclear separation to the femtometer scale. This tight confinement enhances the overlap of the deuteron and triton wavefunctions and thereby increases the quantum tunneling probability \cite{FRANK1947, Alvarez:1957un, Jackson:1957zza, Ponomarev1990, Breunlich1989, Froelich1992}, enabling fusion on a short timescale compared with the muon lifetime. Among hydrogen mixtures, deuterium-tritium (D-T) targets exhibit the highest catalytic efficiency, proceeding via the resonant formation of $dt\mu$ molecules \cite{Ponomarev1976, Faifman1996} followed by a near-instantaneous fusion process (fusion rate in molecule $\lambda_f \sim 10^{12}\,\mathrm{s}^{-1}$):
\begin{equation}
    dt\mu \rightarrow \alpha + n + \mu^- + 17.6\,\mathrm{MeV}.
    \label{eq:dtmu-fusion-formula}
\end{equation}
Unless captured by the recoiling $\alpha$ particle (the $\alpha$-sticking loss) \cite{Petitjean1992, Kamimura2023}, the muon is released to catalyze subsequent reaction cycles. Because resonant molecular formation in dense D-T mixtures ($\sim 10^8\,\mathrm{s}^{-1}$) outpaces free muon decay ($\lambda_0 \approx 0.455 \times 10^6\,\mathrm{s}^{-1}$) by over two orders of magnitude, a single muon can catalyze over a hundred fusion events. Aside from its potential utility as an intense $14\,\mathrm{MeV}$ neutron source, $\mu$CF provides a rigorous testing ground for few-body quantum dynamics, low-energy nuclear reactions, and exotic atomic processes.

Accurately modeling the catalytic cycle is challenging at elevated temperatures, where thermal energies begin to overlap the epithermal resonance region. Muons stopped in a D-T target are initially captured into excited Rydberg states ($n \approx 14$). During the sub-nanosecond de-excitation cascade to the $1s$ ground state, radiative and external Auger transitions compete with collisional de-excitation, imparting kinetic recoil energies of tens to hundreds of electron volts \cite{Leon1962, Pohl2001, Faifman2001, Abbott1997, Jensen2002}. Traditional kinetics relied on macroscopic rate equations that assumed instantaneous thermalization \cite{Manshikov1987, Manshikov1988}. However, because resonant $dt\mu$ formation depends sharply on both the collision energy and the hyperfine state of the muonic atom \cite{Faifman1996, Jeitler1995}, Maxwellian-averaged models, by construction, collapse the collision history into a single temperature. They therefore cannot resolve the time ordering of moderation and resonant formation during the first few nanoseconds, nor can they retain the suprathermal tail that persists in steady stage when muon recycling continuously re-injects energetic atoms. 

Microscopic Monte Carlo (MC) simulation avoids these approximations of macroscopic kinetic equations, by explicitly tracking the moderation process, collision history, and spin-state evolution of individual muonic atoms using energy-dependent cross sections. Embedding these microscopic kinetics within a general-purpose particle transport code enables direct coupling between non-equilibrium atomic interactions, primary continuous slowing-down process, realistic 3D target geometry, and the transport of secondary products into surrounding detectors. In this work, we implement an end-to-end $\mu$CF framework within the Geant4 toolkit \cite{Agostinelli2003}. The simulation integrates $\mu^-$ stopping, atomic capture and post-cascade initialization, energy-dependent elastic and inelastic scattering, resonant molecular formation, and nuclear fusion competing with $\alpha$-sticking and muon decay.

After benchmarking the simulation code against experimental cycling rates at $T = 550\,\mathrm{K}$ and $800\,\mathrm{K}$ ($\phi = 0.3\text{--}0.5\,\mathrm{LHD}$), we investigate non-equilibrium kinetics in a high-temperature, high-density regime ($T = 1000\,\mathrm{K}$, $\phi = 1.0\,\mathrm{LHD}$). Simulating the coupled isotopic, hyperfine, and kinetic relaxation reveals a persistent suprathermal tail under dynamic equilibrium and yields key experimental observables, including prompt neutron time spectra, steady-stage cycling rates ($\lambda_c$), and fusion yields per muon ($Y_n$). Predictions of $\mu$CF at temperatures and densities beyond the range of previous measurements are provided to guide future experiments. The influence of the persistent suprathermal tail caused by incomplete kinetic thermalization on the cycling rate and fusion-neutron yield is also examined. 

The remainder of this paper is organized as follows: Sec.~\ref{sec:simulation-framework} describes the simulation framework and Sec.~\ref{sec:model} describes the physical models of $\mu$CF processes; Sec.~\ref{sec:result} presents the benchmark validation and non-equilibrium kinetics at $1000\,\mathrm{K}$; and Sec.~\ref{sec:summary} summarizes our conclusions.

%%%%%%%%%%%%%%%%%%%%%%%%%%%%%%%%%%%%%%%%%%%%%%%%%%%%%%%%%%%%%%%%%%%%%
\section{Simulation Framework}\label{sec:simulation-framework}
%%%%%%%%%%%%%%%%%%%%%%%%%%%%%%%%%%%%%%%%%%%%%%%%%%%%%%%%%%%%%%%%%%%%%

To evaluate the cycling efficiency and fusion yield of muon-catalyzed fusion ($\mu$CF), we developed a full-cycle Monte Carlo code based on Geant4. The simulation code is built within the Geant4 toolkit (version 11.3.2), utilizing its core transport and geometry-tracking infrastructure. Standard electromagnetic slowing-down processes are handled directly by native Geant4 physics models. To incorporate the distinctive, strongly energy-dependent atomic and molecular interactions intrinsic to $\mu$CF, we developed a suite of the custom process classes derived from the standard Geant4 base classes, integrating theoretical mechanisms and evaluated cross-section datasets reported in the literature. Specifically, each reaction channel -- including elastic scattering, hyperfine transitions, isotopic transfer, and resonant molecular formation -- is encapsulated as an independent process and registered in the physics list. Integrating these processes into Geant4 allows modeling arbitrary target geometries and isotopic compositions, while directly supporting the transport of secondary fusion neutrons and decay electrons into surrounding detector volumes for detector simulations of future experiments. 
    
Muon and muonic-particle tracking follows the standard step-based Monte Carlo scheme:
\begin{enumerate}[label=(\roman*), leftmargin=2.5em, itemsep=0.3em]
    \item At the beginning of each step, the macroscopic cross section for each registered physics process is dynamically evaluated from the particle's instantaneous kinetic energy and the target medium density to determine the mean free path and propose a candidate step length.
    \item The interaction is triggered by the process proposing the shortest MC-sampled step length; the specific target molecule participating in the collision is then selected based on the target isotopic composition and the corresponding partial cross sections.
    \item The collision kinematics are transformed into the center-of-mass frame to evaluate the scattering angle and final-state energy partitioning, followed by an inverse transformation back to the laboratory frame to update the primary particle's state and to generate any secondary particles.
\end{enumerate}
Unlike macroscopic rate-equation model for direct and fast computations based on Maxwellian averages of kinematics, this step-by-step MC approach of dynamical processes naturally captures non-equilibrium transport and epithermal phenomena in $\mu$CF cycle. 

Tracking of an active muon terminates either when it decays spontaneously or when it remains bound to a charged fusion product via effective sticking. In our framework, different bound states -- such as muonic atoms and molecules -- are modeled as distinct particle species; each state transition therefore terminates the parent track and instantiates a secondary track. Because exponential radioactive decay of a particle is memoryless, sampling a decay time of muon independently upon each track creation introduces no statistical bias into the cumulative muon lifetime across the catalytic cycle.

%%%%%%%%%%%%%%%%%%%%%%%%%%%%%%%%%%%%%%%%%%%%%%%%%%%%%%%%%%%%%%%%%%%%%
\section{Physical Modeling}\label{sec:model}
%%%%%%%%%%%%%%%%%%%%%%%%%%%%%%%%%%%%%%%%%%%%%%%%%%%%%%%%%%%%%%%%%%%%%

\begin{figure}[htbp]
    \centering
    \includegraphics[width=0.68\textwidth]{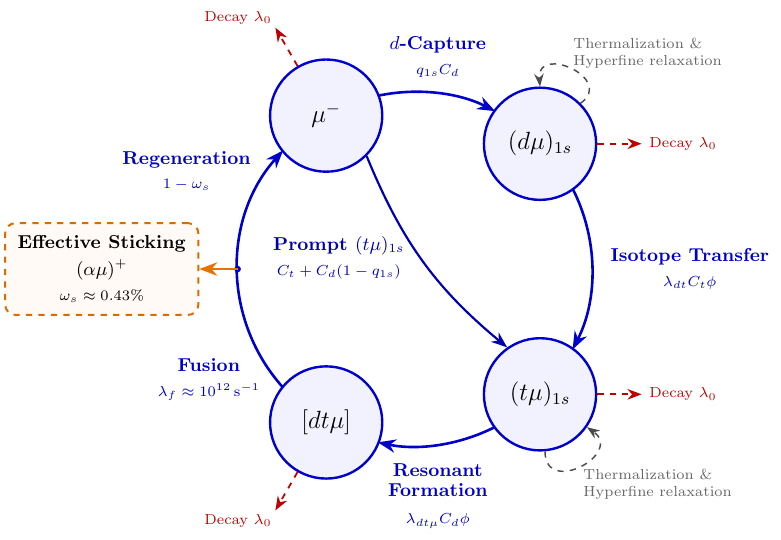}
    \caption{Schematic of the primary D-T catalytic cycle embedded in the Geant4 simulation framework.}
    \label{fig:mucf_cycle}
\end{figure}

An overview of the primary D-T catalytic cycle modeled in the simulation is illustrated in Fig.~\ref{fig:mucf_cycle}. The full simulation of particle transport and complete catalytic cycle is provided by our MC simulation code.  

%%%%%%%%%%%%%%%%%%%%%%%%%%%%%%%%%%%%%%%%%%%%%%%%%%%%%%%%%%%%%%%%%%%%%
\subsection{Atomic Capture and Cascade De-excitation}\label{subsec:muon-capture}
    
The $\mu$CF cycle begins with the deceleration and atomic capture of negative muons in the target medium. Energetic negative muons injected into the hydrogen isotope mixture lose kinetic energy primarily through ionization and atomic excitation \cite{Froelich1992}. Once moderated to the electron-volt scale, the muons are captured by ambient hydrogen isotope nuclei into highly excited Rydberg states with a principal quantum number $n \sim \sqrt{m_\mu / m_e} \approx 14$. 

In high-density targets, these exotic atoms de-excite to the $1s$ ground state within $\sim 1\,\mathrm{ns}$, proceeding primarily via external Auger transitions, radiative decay, and Coulomb de-excitation \cite{Markushin1994, Markushin1999, Bystritsky1999}. Because the cascade is rapid and the intermediate transitions of muon orbit do not govern the downstream kinetics, we omit explicit step-by-step tracking and treat the de-excitation parametrically in one step: ground-state muonic-atom tracks are initialized at the $\mu^-$ stopping vertex, with their post-cascade kinematic and spin states sampled accordingly. The fundamental physical properties of these ground-state species implemented in the code are summarized in Table~\ref{tab:muonic_atoms}. Clear isotope shifts of the atomic energy levels and small hyperfine splittings are observed. 
    
\begin{table}[htbp]
    \centering
    \begin{threeparttable}
    \renewcommand{\arraystretch}{1.2}
    \setlength{\tabcolsep}{2.5mm} 
    \caption{Fundamental physical properties of muonic hydrogen atoms \cite{Adamczak1996}.}
    \label{tab:muonic_atoms}
    \begin{tabular}{lccc}
        \toprule
        \makecell{Muonic Atom\\($A\mu$)} & 
        \makecell{Nuclear Mass\\$M_A$ ($m_e$)} & 
        \makecell{Ground-State Energy\\$E_{1s}$ (eV)} & 
        \makecell{Hyperfine Splitting\\$\Delta E^{\mathrm{hfs}}$ (eV)} \\
        \midrule
        $p\mu$ & 1836.152 & $-2528.517$ & 0.1820 \\
        $d\mu$ & 3670.481 & $-2663.226$ & 0.0485 \\
        $t\mu$ & 5496.918 & $-2711.268$ & 0.2373 \\
        \bottomrule
    \end{tabular}
    \begin{tablenotes}
        \footnotesize
        \item \textit{Note:} $m_e$ denotes the electron rest mass.
    \end{tablenotes}
    \end{threeparttable}
\end{table}

For each ground-state muonic-atom track, three key post-cascade quantities are sampled at initialization: 
\begin{enumerate}[label=(\alph*), leftmargin=2.5em, itemsep=0.4em]
    \item \textbf{$q_{1s}$ probability and atomic species determination}: Initial atomic capture by deuterons and tritons is governed by their relative concentrations $C_d$ and $C_t$. In D-T mixtures, negative muons initially captured by deuterons can undergo isotopic exchange with ambient tritium before reaching the ground state ($(d\mu)^* + t \rightarrow (t\mu)^* + d$). The probability that an excited $(d\mu)^*$ atom successfully cascades to the $1s$ ground state prior to isotopic exchange is quantified by the $q_{1s}$ factor. Based on experimental data and theoretical evaluations \cite{Ackerbauer1999, Bom2001, Bom2005, Wilhelm1994}, $q_{1s}$ is parameterized as a function of tritium concentration and target density as: 
    \begin{equation}
        q_{1s}(C_t, \phi) = \frac{1}{1 + (b + c\phi)C_t},
        \label{eq:q1s}
    \end{equation}
    where $C_t$ is the relative tritium atomic concentration, $\phi$ is the target density normalized to liquid hydrogen density (LHD), $b = 7.0$, and $c = 1.0$. In the simulation, when a muon is captured, the resulting ground-state particle is initialized as $d\mu(1s)$ with probability $q_{1s}$, and as $t\mu(1s)$ with probability $1 - q_{1s}$ accordingly. The negative muon captured by a nucleus directly yields the muonic atom at the ground state. 
    
    \item \textbf{Initial kinetic energy distribution of muonic atom}: During the cascade, external Auger transitions and Coulomb de-excitation impart a recoil energy to the muonic atom, competing with collisional moderation process. As a result, a substantial fraction of ground-state atoms emerge with kinetic energies well above thermal equilibrium \cite{Markushin1994, Faifman2001, Pohl2001, Abbott1997, Jensen2002}. Following the phenomenological formulation in Refs.~\cite{Abbott1997, Adamczak2009}, the initial kinetic energy is sampled from a double-Maxwellian distribution:
    \begin{equation}
        \mathcal{M}(E; f) = (1-f)\mathcal{M}_{\mathrm{th}}(E; T) + f\mathcal{M}_{\mathrm{epi}}(E; T_{\mathrm{epi}}), \quad 0 \le f \le 1,
        \label{eq:DoubleMaxwell}
    \end{equation} 
    where $\mathcal{M}_{\mathrm{th}}$ represents the thermalized component at target temperature $T$, $\mathcal{M}_{\mathrm{epi}}$ denotes the epithermal component characterized by an effective temperature $T_{\mathrm{epi}}$, and the global cascade parameters are set to an epithermal fraction of $f = 0.5$ and an average epithermal kinetic energy of $\langle E_{\mathrm{epi}} \rangle = \frac{3}{2} k_B T_{\mathrm{epi}} = 10\,\mathrm{eV}$. These parameters are treated here as effective parameters of the post-cascade distribution rather than as first-principles outputs of cascade calculations. They are chosen to represent the presence of a high-energy component while allowing the median post-cascade energy to remain in the few-eV range, consistent with cascade calculations \cite{Jensen2002, Markushin1994}. A dedicated cascade calculation would be required to replace this effective parametrization with a fully first-principles initial distribution. 

    \textbf{Hyperfine spin states}: The hyperfine spin states $F$ of the $1s$ atoms are populated according to their statistical weights: for $p\mu$ and $t\mu$, the singlet ($F = 0$) and triplet ($F = 1$) states are assigned with probabilities of $\eta_{0} = 1/4$ and $\eta_{1} = 3/4$, respectively; for $d\mu$ atom, the doublet ($F = 1/2$) and quartet ($F = 3/2$) states are assigned with $\eta_{1/2} = 1/3$ and $\eta_{3/2} = 2/3$. 
\end{enumerate}

%%%%%%%%%%%%%%%%%%%%%%%%%%%%%%%%%%%%%%%%%%%%%%%%%%%%%%%%%%%%%%%%%%%%%
\subsection{Energy-Dependent Scattering Processes and Non-Equilibrium Moderation}\label{subsec:muon-thermalization}

Following the cascade, ground-state muonic atoms propagate through the target medium, undergoing both elastic and inelastic collisions with ambient diatomic hydrogen molecules. The primary collision channels are explicitly modeled in our framework, which include: 
\begin{enumerate}[label=(\arabic*), leftmargin=2em, itemsep=0.5em]
    \item \textbf{Elastic Scattering}:
    \begin{equation}
        \label{eq:elastic}
        (A\mu)_{\rm F} + BC \rightarrow (A\mu)_{\rm F} + BC,
    \end{equation}

    \item \textbf{Hyperfine Transition (spin-flip)}:
    \begin{equation}
        \label{eq:spin-flip}
        (A\mu)_{\rm F} + BC \rightarrow (A\mu)_{\rm F^{\prime}} + BC,
    \end{equation}

    \item \textbf{Isotopic Transfer}:
    \begin{equation}
        \label{eq:charge-exchange}
        A\mu + BC \rightarrow B\mu + AC,
    \end{equation}
\end{enumerate}
where $A\mu, B\mu \in \{p\mu, d\mu, t\mu\}$ denote muonic atoms with hyperfine spin states $F$ and $F^{\prime}$, and $A, B, C \in \{\text{H, D, T}\}$ represent the isotopic nuclei in the muonic atoms or the target diatomic molecules.

Muonic atom moderation occurs primarily through elastic scattering. Exoergic channels -- specifically hyperfine de-excitation and isotopic transfer -- release discrete reaction energies that impart significant recoil kinetic energy to the muonic atoms, thereby delaying thermalization. Conversely, endoergic channels have energy thresholds below which they are kinematically forbidden and their cross sections vanish \cite{Cohen1991_2, Adamczak1996}. Energy-dependent cross sections for the processes in Eqs.~\eqref{eq:elastic}-\eqref{eq:charge-exchange} are taken from quantum-mechanical calculations by Adamczak \cite{Adamczak1996}, with theoretical spin-flip cross sections scaled by a factor of 0.6 to match the experimental data \cite{Voropaev2001, Balin2011}. 

Because these cross sections depend strongly on energy across the thermal and epithermal regimes, the post-collision kinetic energy must be evaluated precisely at each tracking step to determine subsequent interaction probabilities. To construct the two-body collision kinematics described above, the effective target mass $M_{\mathrm{target}}$ of the collision partner is assigned according to the active channel. For elastic scattering, $M_{\mathrm{target}}$ depends on the incident laboratory kinetic energy $E_{\mathrm{lab}}$ across two separated regimes:
\begin{enumerate}[label=(\alph*), leftmargin=2.5em, itemsep=0.3em]
    \item \textbf{Epithermal regime ($E_{\mathrm{lab}} > 1\,\mathrm{eV}$)}: Because the collision energy far exceeds both the molecular binding energy and electronic screening potentials, molecular effects are neglected and the collision partner is treated directly as one bare nucleus of mass $M_{\mathrm{target}} = m_B$ \cite{Cohen1991_1, Cohen1991_2, Cohen1991_3}. $B$ denotes the nucleus in the diatomic molecule that directly participates in the collision.

    \item \textbf{Low-energy regime ($E_{\mathrm{lab}} \le 1\,\mathrm{eV}$)}: Below $1\,\mathrm{eV}$, molecular rotation significantly alters energy and momentum transfer. Rotational degrees of freedom are treated quasi-classically via the Sachs-Teller mass tensor formalism \cite{Cohen1986}, which approximates the bound nucleus $B$ in molecule $BC$ as a free quasi-particle with an orientation-dependent effective mass $M_{\mathrm{target}} = M_{B}^{\mathrm{eff}}$: 
    \begin{equation}
        M_{B}^{\mathrm{eff}} = \frac{m_{B} + m_{C}}{1 + \frac{m_{C}}{m_{B}}\sin^{2}\beta},
        \label{eq:SachsTeller}
    \end{equation}
    where $m_{B}$ and $m_{C}$ are the bare nuclear masses in the diatomic molecule $BC$, and $\beta$ is the instantaneous angle between the internuclear axis and the momentum-transfer vector. Assuming an isotropic molecular gas, $\cos\beta$ is sampled uniformly in full range of $[-1, 1]$. The $1\,\mathrm{eV}$ threshold is a numerical implementation choice; it separates the regime in which rotational coupling is treated through an effective mass from the regime in which the collision partner is approximated as a bare nucleus.
\end{enumerate}
For hyperfine transitions and isotopic transfer, the collision partner is treated as the intact molecule with $M_{\mathrm{target}} = m_B + m_C$. Across all channels, target thermal motion is included by sampling the target velocity directly from an isotropic 3D Maxwellian distribution at temperature $T$. The collision kinematics are then solved in the center-of-mass frame, and the resulting final states are transformed back to the laboratory frame to update the muonic atom's kinematics.

%%%%%%%%%%%%%%%%%%%%%%%%%%%%%%%%%%%%%%%%%%%%%%%%%%%%%%%%%%%%%%%%%%%%%
\subsection{Resonant Molecular Formation Rate and Nuclear Fusion Kinetics}\label{subsec:muon-formation}

Muonic molecule formation is the rate-limiting step governing the overall $\mu$CF efficiency. It proceeds predominantly through resonant collisions between ground-state muonic atoms and ambient hydrogen-isotope molecules, in which the excess collision energy excites rovibrational states of the resulting mesomolecular complex. Because these weakly bound complexes can spontaneously dissociate via back-decay prior to nuclear fusion \cite{Ponomarev1976}, published formation rates typically reflect an effective rate that accounts for muonic molecule survival against dissociation. This effective rate depends sensitively on both the incident collision energy $E$ and the hyperfine state $F$ of the muonic atom \cite{Faifman1996}. To resolve this energy dependence during transient moderation, tabulated formation rates $\lambda_{ij\mu}^{F}(E; T)$ -- conventionally normalized to liquid hydrogen density -- are converted at each tracking step into the microscopic cross sections of molucular formation $\sigma_{ij\mu}^{F}(E; T)$, following the formula:
\begin{equation}
    \sigma_{ij\mu}^{F}(E; T) = \frac{\lambda_{ij\mu}^{F}(E; T)}{v N_0},
    \label{eq:mol-cross-section}
\end{equation}
where $v$ is the laboratory velocity of the incident muonic atom, $N_0 = 4.25 \times 10^{22}\,\mathrm{cm}^{-3}$ is the atomic number density of liquid hydrogen, and the thermal Doppler broadening at the ambient target temperature $T$ is already incorporated into the tabulated rates. For the simple thermalized simulations, $\lambda_{ij\mu}^{F}(E; T)$ in Eq.~\eqref{eq:mol-cross-section} is replaced by the Maxwellian-averaged rate $\lambda_{ij\mu}^{F}(T)$ at target temperature $T$ \cite{Faifman1992}.

Upon muonic molecular formation, the lifetime of the molecule prior to fusion is sampled from an exponential distribution governed by its nuclear fusion rate $\lambda_f$. Following the nuclear fusion, secondary products and muon survival are determined according to the branching ratios and effective $\alpha$-sticking probabilities summarized in Table~\ref{tab:fusion_reactions}. The sticking values quoted in Table~\ref{tab:fusion_reactions} are effective sticking probabilities, i.e., the fractions of muons that remain bound to helium on the cyclically relevant timescale. Initial sticking and subsequent regeneration are not resolved separately in the present implementation.

\begin{table}[htbp]
\centering
\begin{threeparttable}
    \renewcommand{\arraystretch}{1.2}
    \caption{Fusion rates, branching ratios (BR) of fusion channels, and effective $\alpha$-sticking probabilities in different muonic molecular systems \cite{Ponomarev1990, Breunlich1989, Balin2011}.}
    \label{tab:fusion_reactions}
    \begin{tabular*}{\textwidth}{@{\extracolsep{\fill}} l c l l r @{}}
        \toprule
        System & $\lambda_f$ ($\mathrm{s}^{-1}$) & Fusion Channel (BR) & Final State & Fraction \\
        \midrule
        $dt\mu$ & $1.0 \times 10^{12}$ & ${}^{4}\mathrm{He} + n$ ($\approx 100\%$) 
                                     & $(\mu{}^{4}\mathrm{He})^{+} + n$   & 0.43\% \\
                &                      & 
                                     & ${}^{4}\mathrm{He} + n + \mu^{-}$ & 99.57\% \\
        \midrule
        $dd\mu$ & $3.81 \times 10^8$   & ${}^{3}\mathrm{He} + n$ (59.3\%)  
                                    & $(\mu{}^{3}\mathrm{He})^{+} + n$   & 12.2\% \\
                &                      &                                 
                                    & ${}^{3}\mathrm{He} + n + \mu^{-}$ & 87.8\% \\
                &                      & $t + p$ (40.7\%)                
                                    & $t\mu + p$                      & 0.1\% \\
                &                      &                                 
                                    & $t + p + \mu^{-}$               & 99.9\% \\
        \midrule
        $tt\mu$ & $1.5 \times 10^7$    & ${}^{4}\mathrm{He} + 2n$ ($\approx 100\%$) 
                                    & $(\mu{}^{4}\mathrm{He})^{+} + 2n$  & 14\% \\
                &                      &                                          
                                    & ${}^{4}\mathrm{He} + 2n + \mu^{-}$ & 86\% \\
        \bottomrule
    \end{tabular*}
\end{threeparttable}
\end{table}

At each fusion vertex, primary reaction products -- such as $14.1\,\mathrm{MeV}$ neutron and recoiling alpha particle from $dt\mu$ fusion -- are generated and handed over to standard Geant4 tracking. The final state of the muon depends on the effective sticking probability $\omega_s$: with the probability $\omega_s$, the muon remains bound to the helium nucleus as a muonic ion, just removing it from the catalytic cycle until spontaneous decay. Conversely, with probability $1 - \omega_s$, a free negative muon is liberated. Across all non-sticking fusion channels, the emitted muon follows an asymmetric continuous kinetic energy spectrum with a pronounced high-energy tail \cite{Kamimura2023}:
\begin{equation}
    f(E_\mu) \propto \frac{\sqrt{E_\mu}}{(1 + \beta E_\mu)^4}, \quad \text{with } \beta = \frac{1}{7 E_{\mathrm{peak}}},
    \label{eq:muon-regen-ke}
\end{equation}
where the most probably energy is $E_{\mathrm{peak}} = 1.1\,\mathrm{keV}$. The same energy spectrum derived for $dt\mu$ fusion \cite{Kamimura2023} is also adopted here as an approximation for other non-sticking channels, given the dominant contribution of $dt\mu$ to the overall catalytic cycle. The $\mu^-$ liberated is immediately instantiated as a secondary track with the randomly sampled kinetic energy and re-enters the slowing-down and atomic capture sequence, closing the catalytic cycle.

%%%%%%%%%%%%%%%%%%%%%%%%%%%%%%%%%%%%%%%%%%%%%%%%%%%%%%%%%%%%%%%%%%%%%
\section{Simulation Results and Discussion}\label{sec:result}
%%%%%%%%%%%%%%%%%%%%%%%%%%%%%%%%%%%%%%%%%%%%%%%%%%%%%%%%%%%%%%%%%%%%%

First, we perform benchmark runs at $T = 550\,\mathrm{K}$ and $800\,\mathrm{K}$ to validate the simulation code. Second, we systematically evaluate the non-equilibrium cycling kinetics and catalytic yield of $\mu$CF using the Geant4 framework described in Sec.~\ref{sec:model}. The non-equilibrium simulations are conducted primarily at $T = 1000\,\mathrm{K}$ and $\phi = 1.0\,\mathrm{LHD}$ across tritium fractions $0 < C_t < 1$. Third, we predict the cycling rate and fusion-neutron yield at elevated temperatures and densities, covering $T = 800\text{--}1600\,\mathrm{K}$ and $\phi = 0.5\text{--}2.0\,\mathrm{LHD}$, to provide a macroscopic analysis of $\mu$CF efficiency. Fourth, we compare the $\mu$CF predictions obtained under thermalized and non-thermalized assumptions. In all simulations, the free-muon decay rate is fixed at $\lambda_{0} = 0.45516 \times 10^{6}\,\mathrm{s}^{-1}$, and background hydrogen molecules are initialized in the vibrational ground state $v = 0$, with isotopic abundances determined by statistical equilibrium ($\mathrm{D}_2 : \mathrm{DT} : \mathrm{T}_2 = C_d^2 : 2C_d C_t : C_t^2$).

%%%%%%%%%%%%%%%%%%%%%%%%%%%%%%%%%%%%%%%%%%%%%%%%%%%%%%%%%%%%%%%%%%%%%
\subsection{Benchmark with Experimental Data}\label{subsec:benchmark}

Before evaluating the non-equilibrium kinetics at $1000\,\mathrm{K}$, we first benchmark the cycling rate $\lambda_c$ from the thermalized rate model against the measurements of Bom \textit{et al.} \cite{Bom2001, Bom2005} at $T = 550\,\mathrm{K}$ and $800\,\mathrm{K}$ for $\phi = 0.3$, $0.4$, and $0.5\,\mathrm{LHD}$. 

\begin{figure}[htbp]
    \centering
    \includegraphics[width=0.88\textwidth]{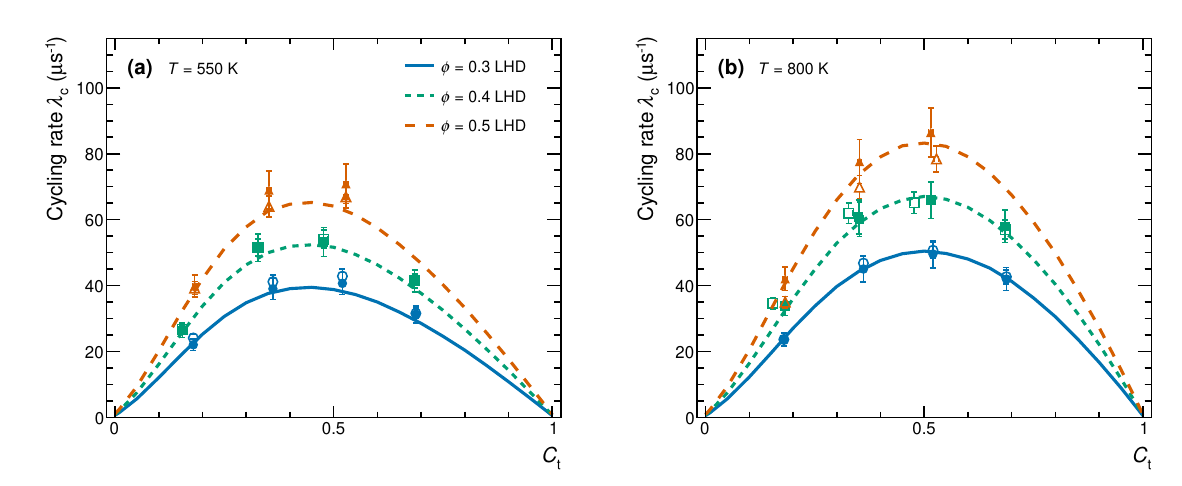}
    \caption{Cycling rate $\lambda_c$ as a function of tritium concentration $C_t$ under different densities and at (a)~$T = 550\,\mathrm{K}$ and (b)~$T = 800\,\mathrm{K}$. Curves denote thermalized Geant4 simulation results scaled by $\eta_{\mathrm{norm}} = 0.70$ for matching the resonant $dt\mu$ formation rate: solid blue ($\phi = 0.3\,\mathrm{LHD}$), dashed green ($0.4\,\mathrm{LHD}$), and long-dashed orange ($0.5\,\mathrm{LHD}$). Experimental benchmark data from Bom \textit{et al.} \cite{Bom2005} (filled symbols) and Bom \textit{et al.} \cite{Bom2001} (open symbols) are plotted for $\phi = 0.3$ (circles), $0.4$ (squares), and $0.5\,\mathrm{LHD}$ (triangles). Error bars show the reported experimental uncertainties.
    }
    \label{fig:cycling_rate_phi05}
\end{figure}

The simulated cycling rates from our code agree well with the experimental data across all six conditions (Fig.~\ref{fig:cycling_rate_phi05}) once a global scaling factor $\eta_{\mathrm{norm}} = 0.70$ is applied to the theoretical resonant $t\mu + \mathrm{DT} \to [(dt\mu)tee]^*$ rate. A similar overestimation of bare theoretical rates at elevated temperatures was also noted by Bom \textit{et al.} \cite{Bom2001, Bom2005}. We retain $\eta_{\mathrm{norm}} = 0.70$ in all subsequent thermalized-average and energy-dependent simulations; because this factor is global, it leaves the relative shape of the energy-dependent resonance profile unchanged.

%%%%%%%%%%%%%%%%%%%%%%%%%%%%%%%%%%%%%%%%%%%%%%%%%%%%%%%%%%%%%%%%%%%%%
\subsection{Microscopic Non-Equilibrium Dynamics}\label{subsec:microscopic-evolution}
    
\begin{figure}[htbp]
    \centering
    \includegraphics[width=0.88\textwidth]{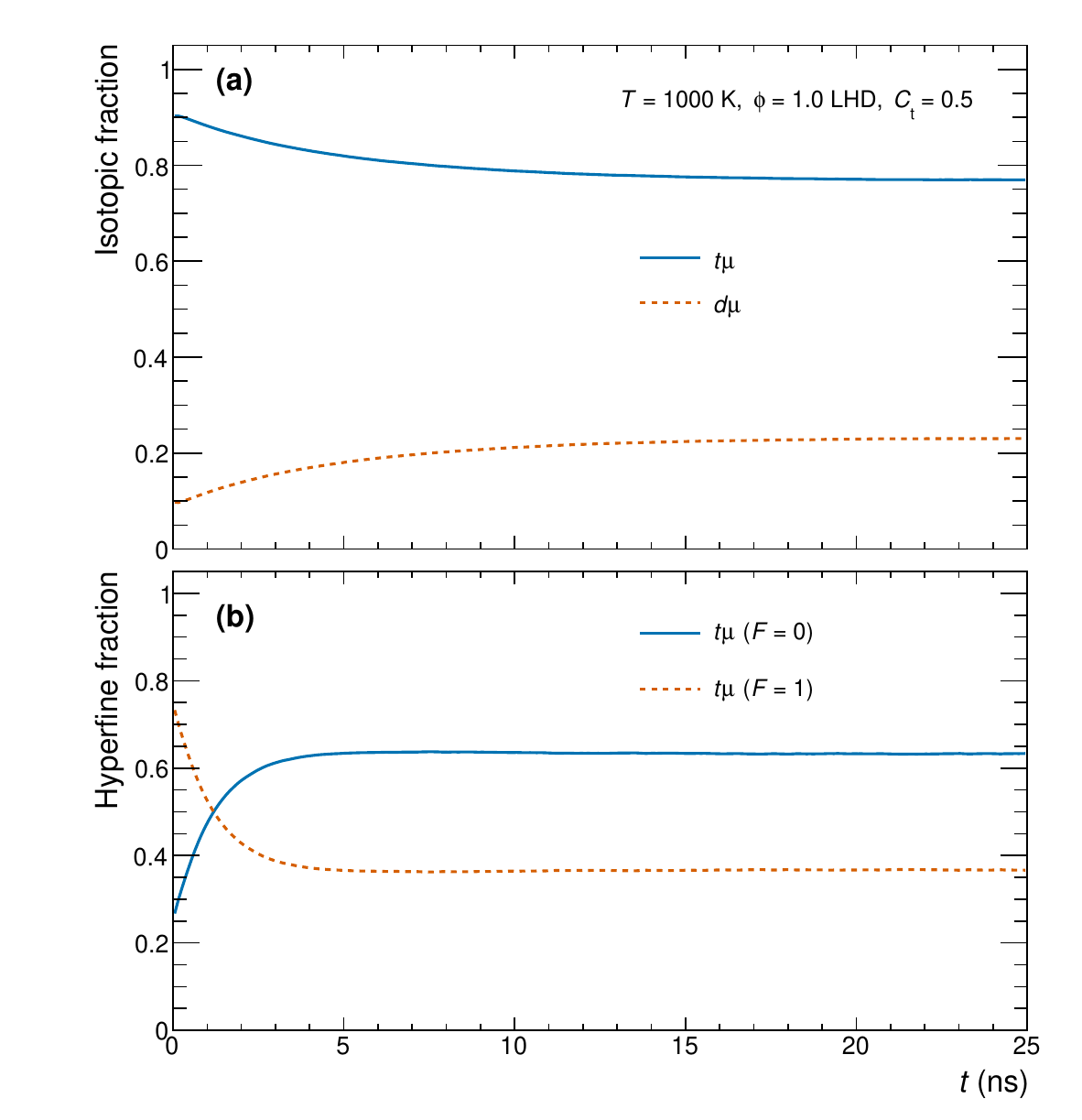}
    \caption{Time evolution of muonic-atom state fractions at $T = 1000\,\mathrm{K}$, $\phi = 1.0\,\mathrm{LHD}$, and $C_t = 0.5$ during sustained catalytic cycling. (a) Isotopic fractions of $t\mu$ (solid blue) and $d\mu$ (dashed orange) relative to the total muonic-atom inventory. (b) Hyperfine spin fractions $F = 0$ (solid blue) and $F = 1$ (dashed orange) within the $t\mu(1s)$ sub-ensemble.
    }
    \label{fig:muonic_atom_population_spin}
\end{figure}

During sustained catalytic cycling, the muonic-atom inventory is continuously replenished by fusion-released muons while settling into a dynamic equilibrium via coupled isotopic transfer and hyperfine relaxation, which is shown in Fig.~\ref{fig:muonic_atom_population_spin}.
    
For an equimolar mixture ($C_d = C_t = 0.5$), Eq.~\eqref{eq:q1s} gives a ground-state survival probability $q_{1s} \approx 0.20$, initializing the prompt $1s$ fractions at $10\%$ for $d\mu$ and $90\%$ for $t\mu$ (see Fig.~\ref{fig:muonic_atom_population_spin}(a)). Because subsequent fusion cycles re-inject muons at this same branching ratio while ground-state isotopic transfer ($\lambda_{dt}$) at $1000\,\mathrm{K}$ is slow compared to resonant $dt\mu$ formation, a kinetic bottleneck forms in the $d\mu(1s)$ channel. The isotopic fractions therefore relax over $\tau_{\mathrm{iso}} \approx 15\,\mathrm{ns}$ to a dynamic steady state of $P_{t\mu} : P_{d\mu} = 0.80 : 0.20$.

Within the $t\mu(1s)$ sub-ensemble, nascent atoms initially populate the triplet and singlet states in a statistical $3:1$ ratio before undergoing collisional spin relaxation (see Fig.~\ref{fig:muonic_atom_population_spin}(b)). Inelastic spin flips rapidly depopulate the triplet state, with spin fractions leveling off on a characteristic timescale $\tau_{\mathrm{spin}} \approx 5\,\mathrm{ns}$. Rather than relaxing entirely to the singlet state, the spin sub-ensemble settles into a dynamic equilibrium sustained by continuous muon recycling, which re-injects nascent $t\mu$ in the statistical $3:1~(F=1/F=0)$ ratio. Because spin relaxation ($\tau_{\mathrm{spin}} \approx 5\,\mathrm{ns}$) is considerably faster than isotopic transfer ($\tau_{\mathrm{iso}} \approx 15\,\mathrm{ns}$), the latter governs the overall relaxation process, bringing the muonic ensemble into a global steady stage after a $\sim 15\,\mathrm{ns}$ transient period.

Nascent $t\mu$ atoms formed via direct atomic capture or $d\mu \to t\mu$ isotopic transfer possess with substantial epithermal energy, allowing them to drive molecular formation as they decelerate. To isolate this transient channel, we define the thermalization cutoff at the mean thermal kinetic energy, $E_{\mathrm{cut}} = \frac{3}{2} k_B T$, designating reactions at $E_k > E_{\mathrm{cut}}$ as epithermal and those at $E_k \le E_{\mathrm{cut}}$ as thermalized. This cutoff is a bookkeeping convention rather than a sharp physical boundary; its role is to separate formation during moderation from formation after the ensemble has reached the thermal energy scale.

\begin{figure}[htbp]
    \centering
    \includegraphics[width=0.88\textwidth]{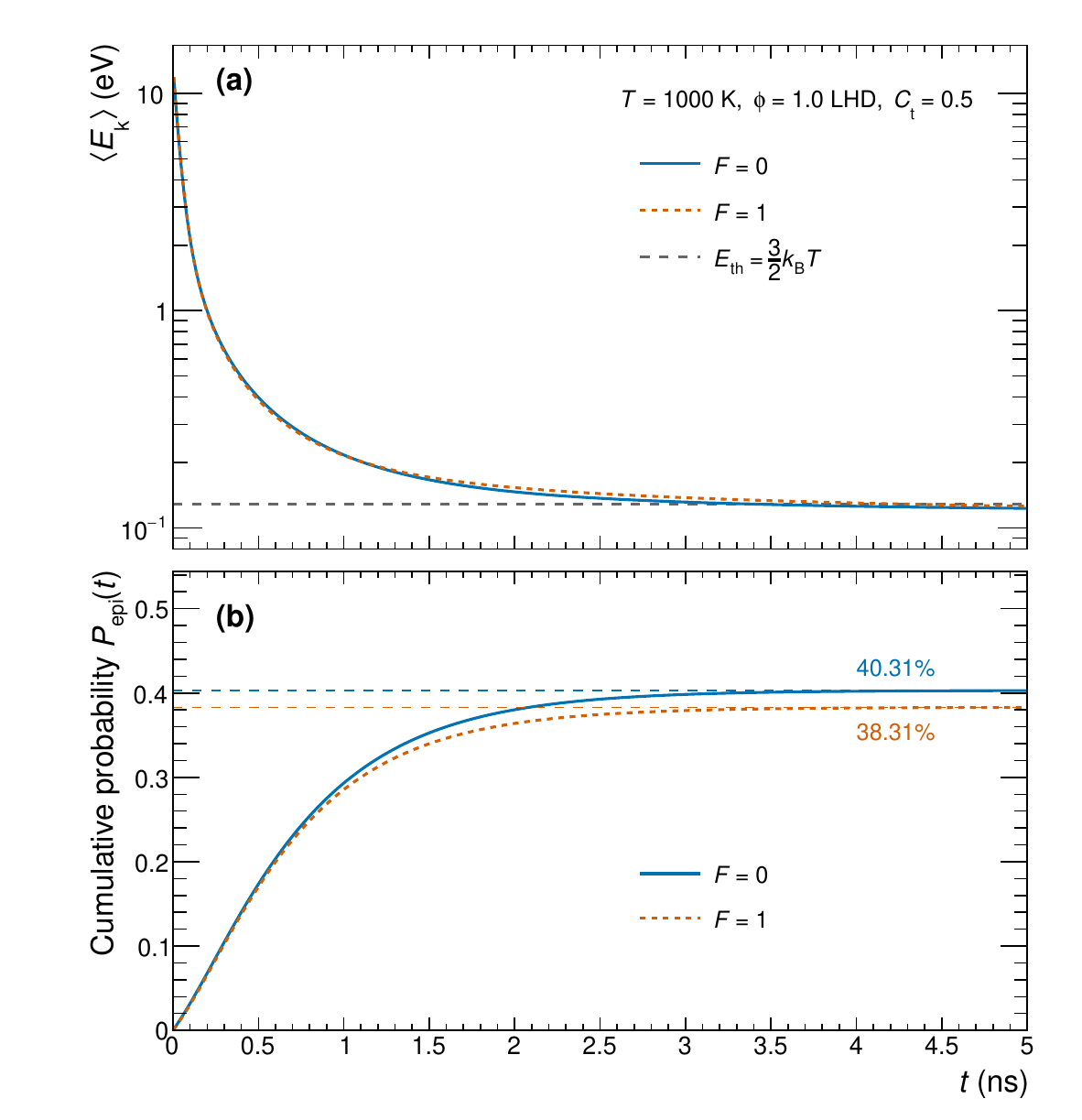}
    \caption{Epithermal moderation and resonant $dt\mu$ formation kinetics for nascent $t\mu(1s)$ atoms under $T = 1000\,\mathrm{K}$, $\phi = 1.0\,\mathrm{LHD}$, and $C_t = 0.5$ conditions. (a)~Mean kinetic energy $\langle E_k \rangle$ evolution over time, with the slowing-down curves for $F = 0$ (solid blue) and $F = 1$ (dashed orange) hyperfine states; the horizontal dashed line marks the mean thermal energy $E_{\mathrm{th}} = \frac{3}{2} k_B T$. (b)~Cumulative resonant formation probability $P_{\mathrm{epi}}(t)$ during moderation; the dashed horizontal lines indicate asymptotic saturation limits (40.31\% for $F = 0$, 38.31\% for $F = 1$).
    }
    \label{fig:epithermal_slowdown_formation}
\end{figure}

Elastic scattering moderates nascent $t\mu$ atoms in all hyperfine states to thermal energies within $\tau_{\mathrm{mod}} \approx 3\,\mathrm{ns}$ (see Fig.~\ref{fig:epithermal_slowdown_formation}(a)). Deceleration through the $0.1\text{--}0.6\,\mathrm{eV}$ resonance window drives a steep rise in cumulative epithermal formation, plateauing near $t \approx 3\,\mathrm{ns}$ at $P_{\mathrm{epi}} = 40.31\%$ ($F = 0$) and $38.31\%$ ($F = 1$) (see Fig.~\ref{fig:epithermal_slowdown_formation}(b)).

\begin{figure}[htbp]
    \centering
    \includegraphics[width=0.88\textwidth]{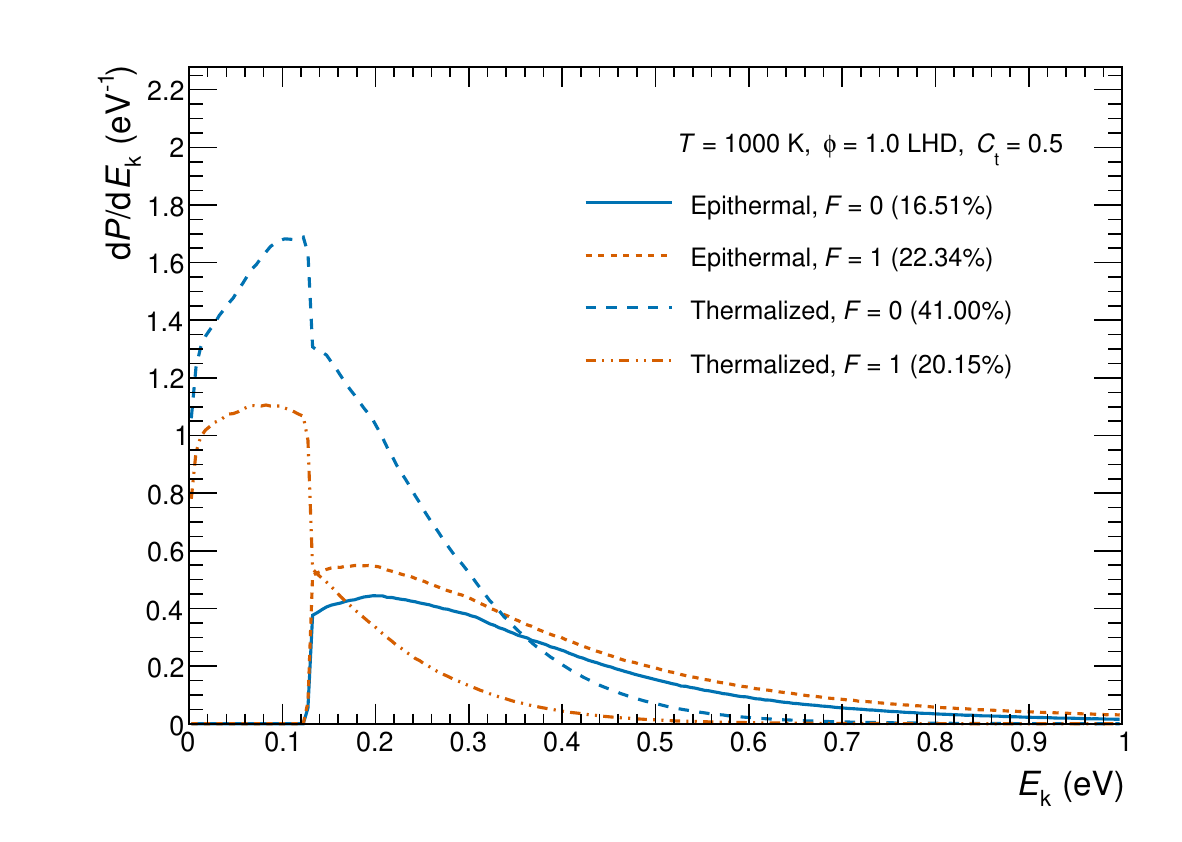}
    \caption{Globally normalized kinetic energy spectra $\mathrm{d}P/\mathrm{d}E_k$ of $t\mu$ atoms contributed to the resonant $dt\mu$ formation ($T = 1000\,\mathrm{K}$, $\phi = 1.0\,\mathrm{LHD}$, $C_t = 0.5$). Curves delineate epithermal ($E_k > E_{\mathrm{cut}}$) formation for $F = 0$ (solid blue) and $F = 1$ (dashed orange), alongside thermalized ($E_k \le E_{\mathrm{cut}}$) formation for $F = 0$ (long-dashed blue) and $F = 1$ (dash-dotted orange), partitioned at $E_{\mathrm{cut}} = \frac{3}{2} k_B T \approx 0.129\,\mathrm{eV}$. Percentages in the legend indicate the integrated branch fractions ($\int \frac{\mathrm{d}P}{\mathrm{d}E_k}\mathrm{d}E_k$), summing to unity across all four states.
    }
    \label{fig:tu_formation_ke_by_channel}
\end{figure}

Resolving resonant $dt\mu$ formation in hyperfine-state relaxation and thermalization stage reveals that epithermal reactions account for $38.85\%$ of all formation events (see Fig.~\ref{fig:tu_formation_ke_by_channel}), with pronounced triplet dominance ($22.34\%$ for $F = 1$ versus $16.51\%$ for $F = 0$). This disparity reflects the nascent $3:1$ statistical spin distribution, as the rapid resonant formation partly outpaces the collisional $F = 1 \to 0$ de-excitation during moderation. The remaining $61.15\%$ of formation occurs after thermalization. By this stage, spin-flip collisions have largely relaxed the atoms into the singlet state, shifting the dominant reaction pathway to thermalized $F = 0$ formation ($41.00\%$, compared to $20.15\%$ for $F = 1$).

The early deceleration dynamics of these nascent muonic atoms are directly observable in the prompt fusion-neutron emission time spectrum. In standard experimental analyses, this early time window is routinely excluded from the single-exponential fits to avoid the non-exponential transient distortions when determining the cycling rate $\lambda_c$ in the steady stage.

\begin{figure}[htbp]
    \centering
    \includegraphics[width=0.82\textwidth]{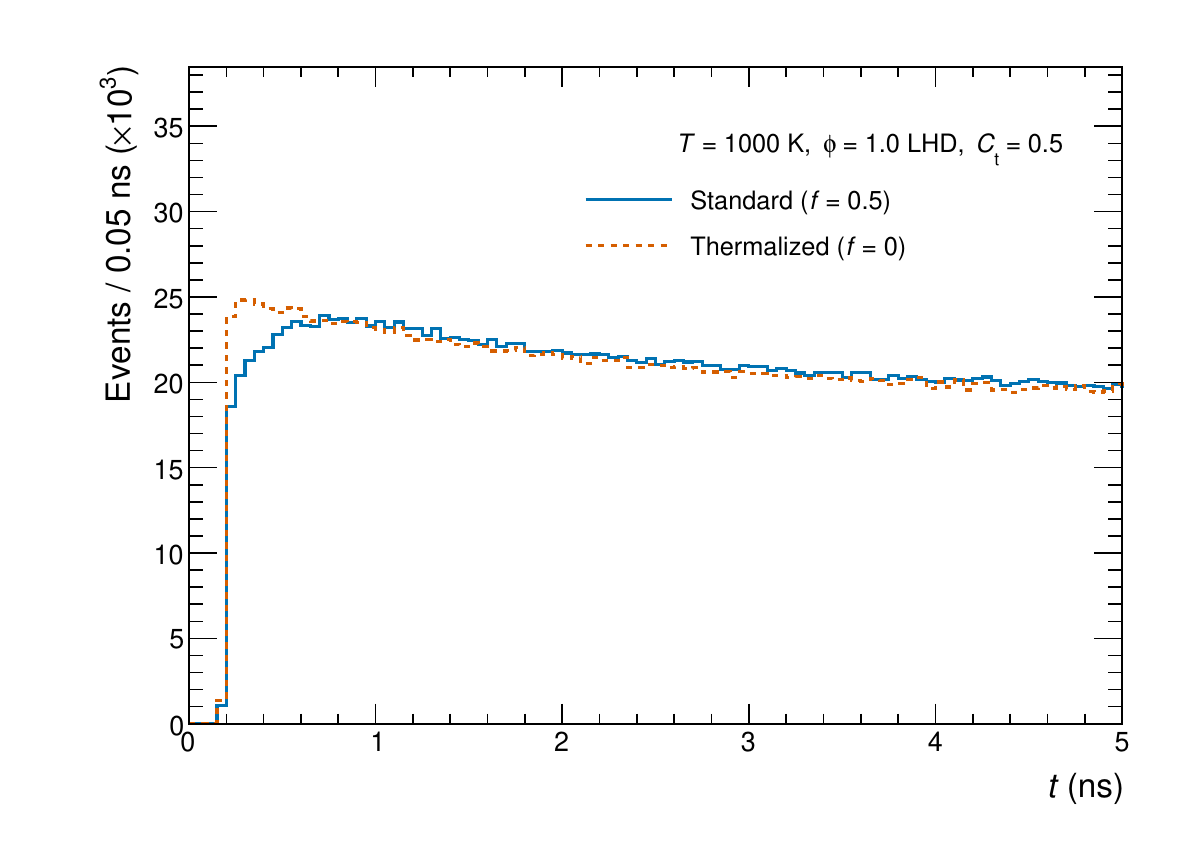}
    \caption{Prompt fusion-neutron time spectra at $T = 1000\,\mathrm{K}$, $\phi = 1.0\,\mathrm{LHD}$, and $C_t = 0.5$ ($50\,\mathrm{ps}$ binning) for the standard cascade (solid blue, $f = 0.5$) and an idealized thermalized baseline (dashed orange, $f = 0$). Elastic moderation delays resonant $dt\mu$ formation, shifting the peak from $t \approx 0.25\,\mathrm{ns}$ to $0.7\text{--}0.8\,\mathrm{ns}$, after which both curves merge within statistical uncertainty.
    }
    \label{fig:early_neutron_time_dist}
\end{figure}

The kinetic delay introduced by epithermal moderation is readily visible when comparing the standard cascade result ($f = 0.5$) against an idealized prompt-thermal baseline ($f = 0$ in Eq.~\eqref{eq:DoubleMaxwell}), which is shown in Fig.~\ref{fig:early_neutron_time_dist}. In the absence of epithermal moderation ($f = 0$), nascent atoms enter the medium already thermalized within the resonance band, triggering immediate resonant formation that yields a sharp neutron peak at $t \approx 0.25\,\mathrm{ns}$. Under realistic cascade conditions ($f = 0.5$), elastic deceleration into the resonance window introduces a sub-nanosecond transit delay ($\Delta t \approx 0.5\,\mathrm{ns}$), retarding the emission peak to $t \approx 0.7\text{--}0.8\,\mathrm{ns}$, after which both curves merge into the single-exponential decay characteristic of steady cycling. This confirms that moderation-induced prompt transients are strictly confined to the sub-nanosecond regime ($\lesssim 1\,\mathrm{ns}$), providing a quantitative physical justification for the empirical early-time cuts routinely applied in experimental data fits. 

After early transients subside, the system reaches a macroscopic steady stage ($t > 15\,\mathrm{ns}$). The continuous epithermal muon injection prevents the $t\mu$ kinetic energy distribution from fully relaxing into a thermal Maxwell--Boltzmann spectrum.
    
\begin{figure}[htbp]
    \centering
    \includegraphics[width=0.88\textwidth]{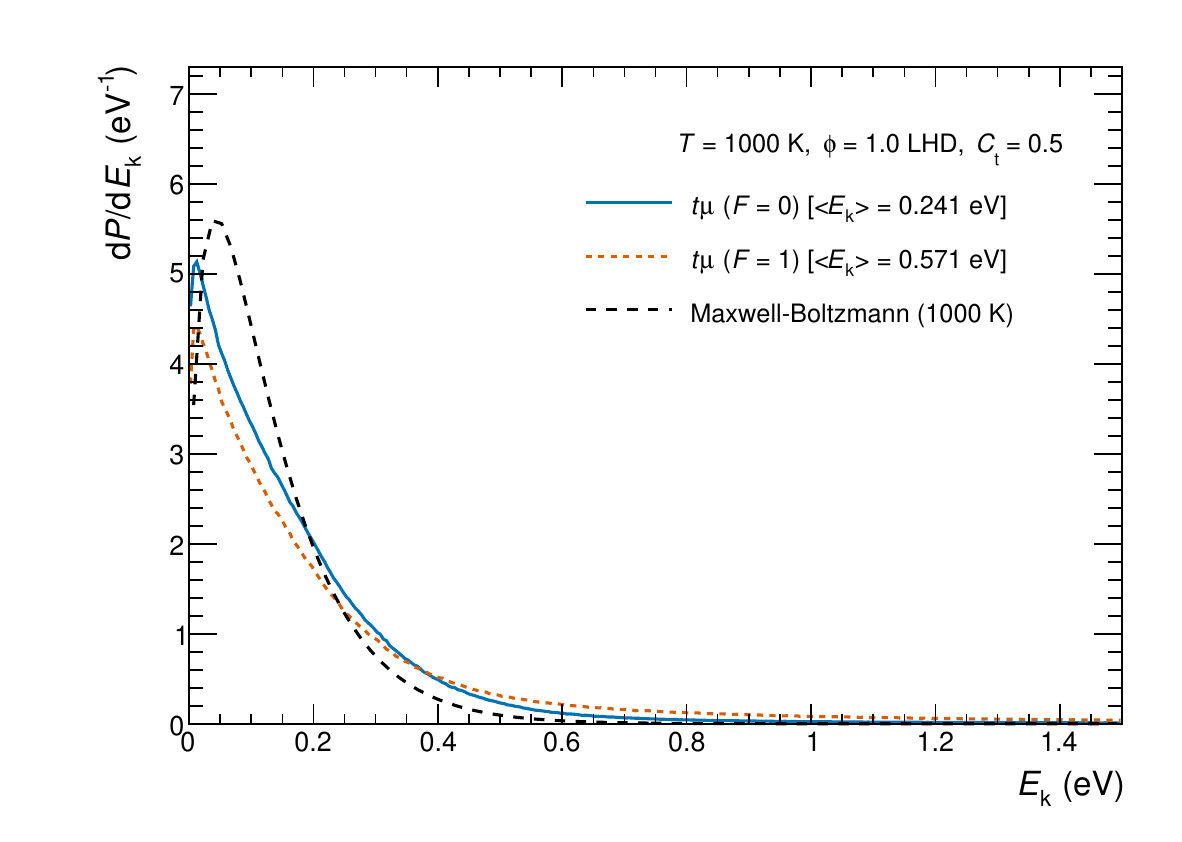}
    \caption{Steady-stage kinetic energy distributions $\mathrm{d}P/\mathrm{d}E_k$ of $t\mu(1s)$ atoms in the dynamic equilibrium regime ($t > 15\,\mathrm{ns}$) at $T = 1000\,\mathrm{K}$, $\phi = 1.0\,\mathrm{LHD}$, and $C_t = 0.5$. Normalized spectra are shown for hyperfine states $F = 0$ (solid blue) and $F = 1$ (dashed orange), with bracketed values indicating the respective mean kinetic energies $\langle E_k \rangle$. The black dashed curve depicts the ideal Maxwell--Boltzmann distribution at $1000\,\mathrm{K}$.
    }
    \label{fig:tu_steadystate_ke_vs_maxwell}
\end{figure}

Instead, both hyperfine states exhibit depleted thermal peaks and persistent suprathermal tails relative to the $1000\,\mathrm{K}$ Maxwellian distribution, which are shown in Fig.~\ref{fig:tu_steadystate_ke_vs_maxwell}. The suprathermal tails are sustained by energetic recoil from isotopic transfer ($d\mu + t \to t\mu + d + 48\,\mathrm{eV}$) and post-fusion muon regeneration. Here we use ``epithermal'' for the transient high-energy component injected by the cascade and for reactions occurring during moderation, and ``suprathermal'' for the steady-stage tail that persists after macroscopic transients have decayed. The two are related but not identical: the former is a source term, whereas the latter is a dynamic balance between continuous injection and incomplete relaxation. 

This non-equilibrium feature is particularly pronounced in the triplet state ($F = 1$). Although nascent atoms are preferentially formed in $F = 1$ state, rapid inelastic spin-flip de-excitation ($F = 1 \to 0$) shortens their lifetime, preventing them from undergoing sufficient moderating collisions. Consequently, $F = 1$ atoms retain a higher average kinetic energy ($\langle E_k \rangle = 0.571\,\mathrm{eV}$, corresponding to $T_{\mathrm{eff}} \approx 4420\,\mathrm{K}$). In contrast, the $F = 0$ state is continually fed both by decelerated atoms and by the $F = 1 \to 0$ de-excitation, yielding an average energy of $\langle E_k \rangle = 0.241\,\mathrm{eV}$ ($T_{\mathrm{eff}} \approx 1867\,\mathrm{K}$), which remains above the thermal value of $\frac{3}{2} k_B T \approx 0.129\,\mathrm{eV}$. Both values lie well above the thermal baseline, indicating that the steady stage is macroscopically stationary but microscopically non-thermalized: the constancy of $\lambda_c$ does not imply that the underlying kinetic energy distribution has relaxed to a Maxwellian. Thus, while the decay of population transients by $t \approx 15\,\mathrm{ns}$ establishes macroscopic steady cycling, this dynamic equilibrium coexists with incomplete microscopic thermalization.

%%%%%%%%%%%%%%%%%%%%%%%%%%%%%%%%%%%%%%%%%%%%%%%%%%%%%%%%%%%%%%%%%%%%%
\subsection{Macroscopic Steady-Stage Kinetics}\label{subsec:steady-state}

After the initial transient ($t \gtrsim 15\,\mathrm{ns}$), the muonic inventory reaches dynamic equilibrium and the fusion-neutron emission follows a single-exponential decay pattern. Within this steady-stage window, we evaluate the macroscopic cycling rate $\lambda_c$ and the average fusion yield per muon $Y_n$ across the full tritium concentration range ($0 < C_t < 1$) under different conditions with different model assumptions.

\begin{figure}[htbp]
	\centering
	\includegraphics[width=0.68\textwidth]{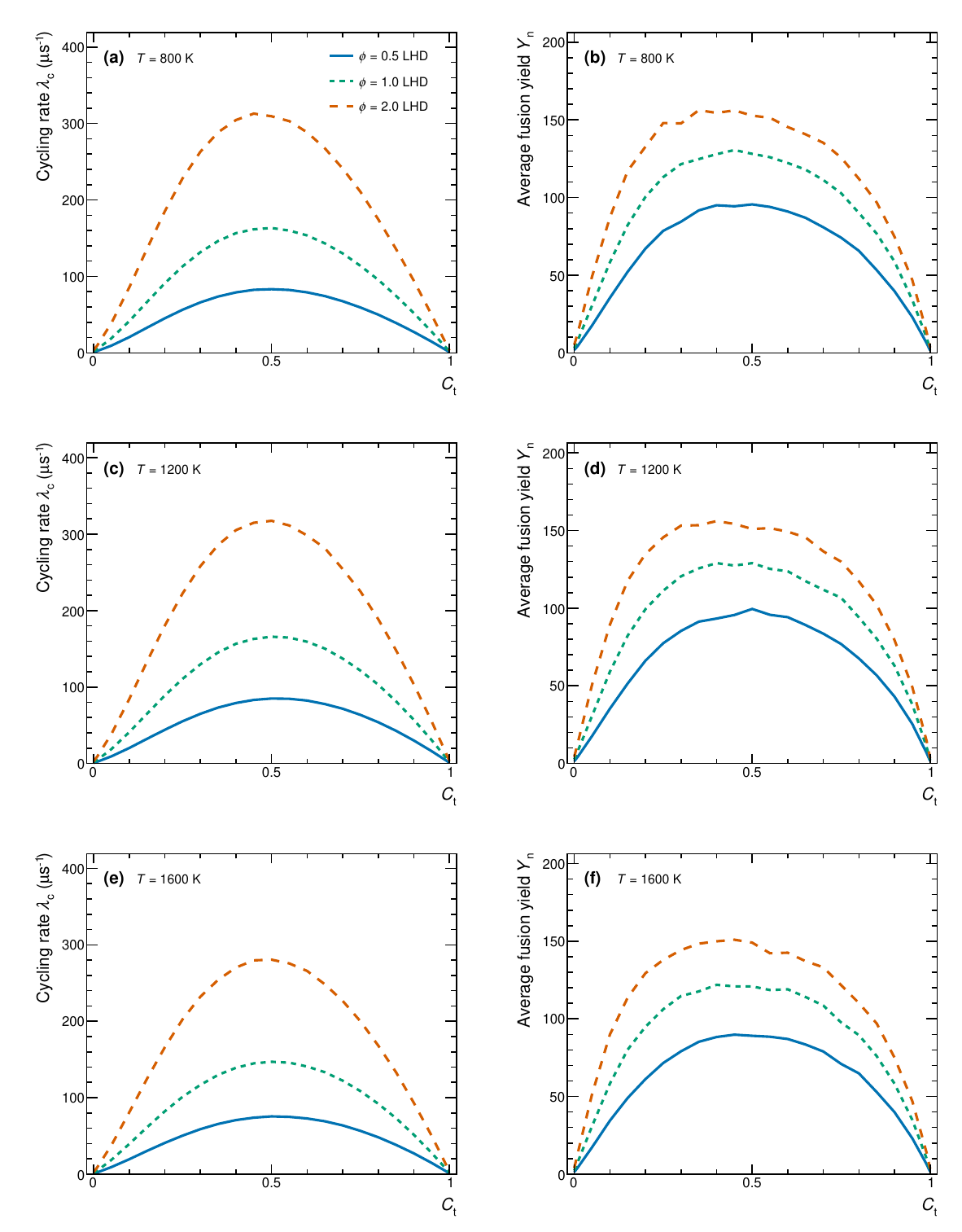}
	\caption{Cycling rate $\lambda_c$ (left column) and average fusion yield $Y_n$ (right column) as functions of tritium concentration $C_t$ simulated with the thermalized rate model at $T = 800\,\mathrm{K}$ (a,~b), $1200\,\mathrm{K}$ (c,~d), and $1600\,\mathrm{K}$ (e,~f). The different curves present the MC simulations at different target densities of $\phi = 0.5\,\mathrm{LHD}$ (solid blue), $1.0\,\mathrm{LHD}$ (dashed green), and $2.0\,\mathrm{LHD}$ (long-dashed orange).
    }
	\label{fig:rate_and_yield_diffT_diffPhi}
\end{figure}

To map a broader operating window for future $\mu$CF experiments, we evaluate $\lambda_c$ and $Y_n$ with the thermalized model at $T = 800$, $1200$, and $1600\,\mathrm{K}$ for target densities of $\phi = 0.5$, $1.0$, and $2.0\,\mathrm{LHD}$ (see Fig.~\ref{fig:rate_and_yield_diffT_diffPhi}). At every temperature, higher density substantially increases $\lambda_c$; at $800\,\mathrm{K}$, for instance, the peak cycling rate rises from $\sim 84\,\mu\mathrm{s}^{-1}$ at $\phi = 0.5\,\mathrm{LHD}$ to $\sim 312\,\mu\mathrm{s}^{-1}$ at $2.0\,\mathrm{LHD}$. Owing to $\alpha$-sticking saturation, the corresponding gain in $Y_n$ shows clear diminishing neutron returns, growing only from $\sim 95$ to $\sim 156$.

As a function of temperature, $\lambda_c$ and $Y_n$ stay near their maxima across $800\text{--}1200\,\mathrm{K}$ before dropping at $1600\,\mathrm{K}$ for the hydrogen targets of three different densities. At $\phi = 1.0\,\mathrm{LHD}$, peak $\lambda_c$ remains in the $163\text{--}170\,\mu\mathrm{s}^{-1}$ range across $800\text{--}1200\,\mathrm{K}$ before falling to $\sim 147\,\mu\mathrm{s}^{-1}$ at $1600\,\mathrm{K}$, while peak $Y_n$ decreases from $\sim 130$ to $\sim 122$. This turnover follows the tabulated thermalized $dt\mu$ formation rate, which peaks around $800\text{--}1000\,\mathrm{K}$ and declines at higher temperatures as the Maxwellian distribution shifts above the main resonance window. Because existing D-T measurements extend only up to $800\,\mathrm{K}$, neither the predicted optimum near $1000\,\mathrm{K}$ nor the subsequent high-temperature turnover has been verified experimentally. Direct measurements at and above $1000\,\mathrm{K}$ would pin down the location of this maximum and the onset of the decline, providing a stringent test of resonant $dt\mu$ formation theory across the upper resonance region.

\begin{figure}[htbp]
	\centering
	\includegraphics[width=0.92\textwidth]{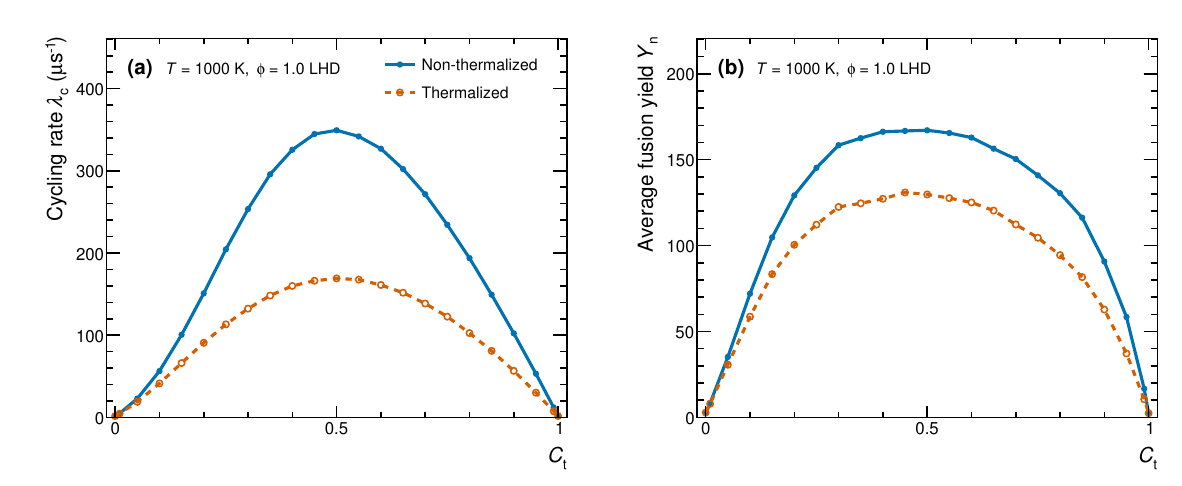}
	\caption{(a)~Cycling rate $\lambda_c$ and (b)~average fusion yield per muon $Y_n$ as functions of tritium concentration $C_t$ at $T = 1000\,\mathrm{K}$ and $\phi = 1.0\,\mathrm{LHD}$. Solid blue curves with filled circles show the non-thermalized simulations using energy-dependent molecular formation rates, and dashed orange curves with open circles show the thermalized simulations using independently tabulated Maxwellian-averaged rates.
    }
	\label{fig:rate_and_yield_under_equilibrium_and_nonequilibrium}
\end{figure}

Figure~\ref{fig:rate_and_yield_under_equilibrium_and_nonequilibrium} compares the steady-stage $\mu$CF cycling rates and fusion neutron yields at $T = 1000\,\mathrm{K}$ and $\phi = 1.0\,\mathrm{LHD}$ obtained with the energy-dependent (non-thermalized) and temperature-dependent (thermalized) formation-rate models. In both models, $\lambda_c(C_t)$ follows a nearly symmetric curve peaking near equimolar composition ($C_t \approx 0.50$), which is shown in Fig.~\ref{fig:rate_and_yield_under_equilibrium_and_nonequilibrium}. This is easily explained with the limitation by $d\mu \to t\mu$ isotopic transfer at low $C_t$ and by deuteron depletion at high $C_t$. The absolute rates, however, differ by roughly a factor of two, reaching $\lambda_c \approx 350\,\mu\mathrm{s}^{-1}$ in the non-thermalized calculation versus $\sim 170\,\mu\mathrm{s}^{-1}$ in the thermalized case. Although the persistent suprathermal $t\mu$ tail (see Sec.~\ref{subsec:microscopic-evolution}) shifts some collisions toward higher-energy resonances, incomplete thermalization is not the primary cause of this discrepancy. Even when averaged over a $1000\,\mathrm{K}$ Maxwellian, the energy-dependent rates remain substantially larger than the tabulated thermalized values \cite{Faifman1992}. The offset originates in the input data sets of models rather than in the simulation method: the thermalized rate tables are built from a restricted set of vibrational transitions, while the $1000\,\mathrm{K}$ energy-dependent rate tables include additional final-state channels. A direct comparison at the Maxwell-averaged level confirms that the latter are intrinsically larger, independent of the suprathermal tail.

In contrast to the peaked $\lambda_c$ profile, the fusion yield $Y_n \approx (\lambda_0 / \lambda_c + \omega_s)^{-1}$ flattens into a broad plateau over intermediate tritium fractions ($0.35 \lesssim C_t \lesssim 0.65$), which is shown in Fig.~\ref{fig:rate_and_yield_under_equilibrium_and_nonequilibrium}(b)). The key feature of $Y_n$ is not its peak value but its insensitivity to $\lambda_c$ over a broad composition range. At the cycling rates reached here, $\lambda_0 / \lambda_c < \omega_s$, so the muon loss rate is dominated by $\alpha$-sticking rather than by free decay. Consequently, the factor-of-two difference in $\lambda_c$ between the two rate models translates into only a $\sim 22\%$ reduction in peak $Y_n$: in the non-thermalized simulation, $Y_n$ remains above $155$ across this range and peaks at $Y_n \approx 169$ ($C_t \approx 0.46\text{--}0.48$), compared with $Y_n \approx 131$ in the thermalized model.

%%%%%%%%%%%%%%%%%%%%%%%%%%%%%%%%%%%%%%%%%%%%%%%%%%%%%%%%%%%%%%%%%%%%%
\section{Summary}\label{sec:summary}
%%%%%%%%%%%%%%%%%%%%%%%%%%%%%%%%%%%%%%%%%%%%%%%%%%%%%%%%%%%%%%%%%%%%%

We have developed and validated a Monte Carlo code under Geant4 framework to simulate muon-catalyzed fusion kinetics in deuterium-tritium (D-T) mixtures without relying on Maxwellian rate-equation approximations. The code tracks individual muonic atoms using energy-dependent microscopic cross sections, directly accounting for post-cascade epithermal initialization, $q_{1s}$ ground-state population scaling, low-energy molecular rotational effects via the Sachs-Teller mass tensor, and competing elastic, inelastic, and resonant molecular formation channels. Benchmarks against experimental data at $T = 550\,\mathrm{K}$ and $800\,\mathrm{K}$ ($\phi = 0.3\text{--}0.5\,\mathrm{LHD}$) confirm that scaling the theoretical resonant $t\mu + \mathrm{DT} \to dt\mu$ rate by a global factor of $\eta_{\mathrm{norm}} = 0.70$ (independent of environment and other conditions) reproduces the measured cycling rates across the entire tritium concentration range.

Simulations of a high-temperature, high-density target ($T = 1000\,\mathrm{K}$, $\phi = 1.0\,\mathrm{LHD}$, $C_t = 0.5$) demonstrate the distinct relaxation timescales and persistent non-equilibrium kinetics from the thermalized model. While elastic scattering moderates nascent $t\mu$ atoms within $\tau_{\mathrm{mod}} \approx 3\,\mathrm{ns}$ and hyperfine collisions equilibrate the spin sub-ensemble over $\tau_{\mathrm{spin}} \approx 5\,\mathrm{ns}$, the overall transition to steady-stage cycling is governed by the slower $d\mu \to t\mu$ isotopic transfer bottleneck ($\tau_{\mathrm{iso}} \approx 15\,\mathrm{ns}$). As these $t\mu$ atoms decelerate through the $0.1\text{--}0.6\,\mathrm{eV}$ resonance window, epithermal atom reactions account for $38.85\%$ of total $dt\mu$ formation, driven primarily by the initial $F = 1$ triplet state ($22.34\%$), before the collisional spin relaxation shifts the thermalized muonic molecule formation largely to the $F = 0$ singlet channel ($41.00\%$). This epithermal moderation delays the prompt fusion-neutron emission peak from $0.25\,\mathrm{ns}$ to $0.7\text{--}0.8\,\mathrm{ns}$. Because moderation transients are confined to the sub-nanosecond regime ($\lesssim 1\,\mathrm{ns}$), this result provides a quantitative basis for the early-time cuts routinely applied in experimental cycling-rate fits. Even in the macroscopic steady stage ($t > 15\,\mathrm{ns}$), continuous muon recycling and $48\,\mathrm{eV}$ isotopic-transfer recoil prevent the complete muonic atom thermalization, sustaining a suprathermal kinetic energy tail with mean energies of $0.571\,\mathrm{eV}$ ($F = 1$) and $0.241\,\mathrm{eV}$ ($F = 0$), well above the thermal baseline of $0.129\,\mathrm{eV}$. The steady stage is therefore macroscopically stationary but microscopically non-thermalized. 

In the regime of steady catalytic stage at $1000\,\mathrm{K}$ and $1.0\,\mathrm{LHD}$, the competition between low-$C_t$ isotopic transfer limitations and deuteron depletion at $C_t$ produces a symmetric, concave cycling-rate function over $C_t$, peaking near equimolar composition ($C_t \approx 0.50$). Unlike the peaked $\lambda_c$ function, the fusion yield per muon forms a broad plateau ($Y_n > 155$ across $0.35 \lesssim C_t \lesssim 0.65$, peaking at $Y_n \approx 169$ with $C_t \approx 0.46\text{--}0.48$); in this regime, $\lambda_0 / \lambda_c < \omega_s$ renders $Y_n$ largely insensitive to $\lambda_c$, confirming that the $\alpha$-sticking rather than the cycling rate limits $\mu$CF efficiency. Embedding this microscopic reaction model directly within Geant4 package combines the non-equilibrium exotic-atom kinetics with realistic three-dimensional particle transport, allowing the full simulations of $\mu$CF to couple muon beam with target-vessel geometries, boundary fusion neutron escape losses, and the secondary particles interacting with the detectors. A study of the temperature dependence at elevated temperatures is important for revealing the dynamics of muonic-molecule formation. Future $\mu$CF experiments at temperatures above 800 K are expected to test the effects of epithermal and non-equilibrium kinetics on the catalytic fusion cycling.

%%%%%%%%%%%%%%%%%%%%%%%%%%%%%%%%%%%%%%%%%%%%%%%%%%%%%%%%%%%%%%%%%%%%%
\section*{Acknowledgments}
%%%%%%%%%%%%%%%%%%%%%%%%%%%%%%%%%%%%%%%%%%%%%%%%%%%%%%%%%%%%%%%%%%%%%
This work is partly supported by the Research Program of State Key Laboratory of Heavy Ion Science and Technology, Institute of Modern Physics, Chinese Academy of Sciences (Grant No. HIST2025CS08), and the National Key R\&D Program of China (Grant Nos. 2024YFE0109800 and 2024YFE0109802).

\bibliographystyle{unsrt}
\bibliography{references}

@article{Froelich1992,
	author = {P. Froelich},
	title = {Muon catalysed fusion Chemical confinement of nuclei within the muonic molecule {$dt\mu$}},
	journal = {Advances in Physics},
	volume = {41},
	number = {5},
	pages = {405--508},
	year = {1992},
	publisher = {Taylor \& Francis},
	doi = {10.1080/00018739200101533},
	url = {https://doi.org/10.1080/00018739200101533},
	eprint = {https://doi.org/10.1080/00018739200101533}
}

@article{Markushin1999,
	author = {Markushin, V. E.},
	title = {Cascade in muonic and pionic atoms with Z = 1},
	journal = {Hyperfine Interactions},
	volume = {119},
	number = {1},
	pages = {11-21},
	year = {1999},
	issn = {1572-9540},
	doi = {10.1023/A:1012642215730},
	url = {https://doi.org/10.1023/A:1012642215730}
}

@article{Faifman2001,
	author = {Faifman, M. P. and Men'Shikov, L. I.},
	title = {Cascade Processes in Muonic Hydrogen Atoms},
	journal = {Hyperfine Interactions},
	volume = {138},
	number = {1},
	pages = {61-70},
	year = {2001},
	issn = {1572-9540},
	doi = {10.1023/A:1020838415145},
	url = {https://doi.org/10.1023/A:1020838415145}
}

@article{Pohl2001,
	author = {Pohl, R. and Daniel, H. and Hartmann, F. J. and Hauser, P. and Liu, Y. W. and Kottmann, F. and Maierl, C. and Markushin, V. E. and Mühlbauer, M. and Petitjean, C. and Schott, W. and Taqqu, D.},
	title = {Observation of the Molecular Quenching of $\mu$p(2S) Atoms},
	journal = {Hyperfine Interactions},
	volume = {138},
	number = {1},
	pages = {35--40},
	year = {2001},
	month = {Dec},
	issn = {1572-9540},
	doi = {10.1023/A:1020830229258},
	url = {https://doi.org/10.1023/A:1020830229258}
}

@article{Ackerbauer1999,
	author = {P. Ackerbauer and J. Werner and W.H. Breunlich and M. Cargnelli and S. Fussy and M. Jeitler and P. Kammel and J. Marton and A. Scrinzi and J. Zmeskal and J. Bistirlich and K.M. Crowe and J. Kurck and C. Petitjean and R.H. Sherman and H. Bossy and H. Daniel and F.J. Hartmann and W. Neumann and G. Schmidt and M.P. Faifman},
	title = {Experimental investigation of muon-catalyzed dt fusion at cryogenic temperatures},
	journal = {Nuclear Physics A},
	volume = {652},
	number = {4},
	pages = {311-338},
	year = {1999},
	issn = {0375-9474},
	doi = {10.1016/S0375-9474(99)00168-2},
	url = {https://www.sciencedirect.com/science/article/pii/S0375947499001682}
}

@article{Bom2001,
	author = {V. R. Bom and J. N. Bradbury and J. D. Davies and A. M. Demin and D. L. Demin and C. W. E. van Eijk and V. V. Filchenkov and A. N. Golubkov and N. N. Grafov and V. G. Grebinnik and S. K. Grishechkin and K. I. Gritsaj and V. G. Klevtsov and A. D. Konin and A. A. Kukolkin and S. V. Medved' and V. A. Nazarov and V. V. Perevozchikov and A. N. Ponomarev and V. Ya. Rozhkov and A. I. Rudenko and S. M. Sadetsky and Yu. V. Smirenin and N. I. Voropaev and A. A. Yukhimchuk and S. A. Yukhimchuk and V. G. Zinov and S. V. Zlatoustovskii},
	title = {Investigation of the Parameters of Muon-Catalyzed Fusion in Double D/T Mixture at High Temperature and Density},
	journal = {Hyperfine Interactions},
	volume = {138},
	number = {1},
	pages = {213-223},
	year = {2001},
	issn = {1572-9540},
	doi = {10.1023/A:1020887809210},
	url = {https://doi.org/10.1023/A:1020887809210}
}

@article{Bom2005,
	author = {V. R. Bom and A. M. Demin and D. L. Demin and C. W. E. van Eijk and M. P. Faifman and V. V. Filchenkov and A. N. Golubkov and N. N. Grafov and S. K. Grishechkin and K. I. Gritsaj and V. G. Klevtsov and A. D. Konin and A. V. Kuryakin and S. V. Medved’ and R. K. Musyaev and V. V. Perevozchikov and A. I. Rudenko and S. M. Sadetsky and Yu. I. Vinogradov and A. A. Yukhimchuk and S. A. Yukhimchuk and V. G. Zinov and S. V. Zlatoustovskii},
	title = {Experimental investigation of muon-catalyzed dt fusion in wide ranges of D/T mixture conditions},
	journal = {Journal of Experimental and Theoretical Physics},
	volume = {100},
	number = {4},
	pages = {663-687},
	year = {2005},
	issn = {1090-6509},
	doi = {10.1134/1.1926428},
	url = {https://doi.org/10.1134/1.1926428}
}

@article{Wilhelm1994,
	author = {Wilhelm Czapli{\'n}ski and Adam Gu{\l}a and Andrey Kravtsov and Alexander Mikhailov and Nicolai Popov},
	title = {Muon transfer in excited muonic hydrogen},
	journal = {Phys. Rev. A},
	volume = {50},
	number = {1},
	pages = {518--524},
	year = {1994},
	doi = {10.1103/PhysRevA.50.518},
	url = {https://link.aps.org/doi/10.1103/PhysRevA.50.518}
}

@article{Markushin1994,
	author = {Markushin, V. E.},
	title = {Atomic cascade in muonic hydrogen and the problem of kinetic-energy distribution in the ground state},
	journal = {Phys. Rev. A},
	volume = {50},
	number = {2},
	pages = {1137-1143},
	year = {1994},
	month = {Aug},
	publisher = {American Physical Society},
	doi = {10.1103/PhysRevA.50.1137},
	url = {https://link.aps.org/doi/10.1103/PhysRevA.50.1137}
}

@article{Bystritsky1999,
	author = {Bystritsky, V. and Czaplinski, W. and Popov, N.},
	title = {Dynamics of muonic atom cascade in hydrogen-helium mixtures},
	journal = {The European Physical Journal D - Atomic, Molecular, Optical and Plasma Physics},
	volume = {5},
	number = {2},
	pages = {185-191},
	year = {1999},
	issn = {1434-6079},
	doi = {10.1007/s100530050243},
	url = {https://doi.org/10.1007/s100530050243}
}

@article{Abbott1997,
	author = {Abbott, D. J. and Chen, G. F. and Guss, P. and Hancock, A. D. and Kraiman, J. B. and Siegel, R. T. and Vulcan, W. F. and Viel, D. W. and Welsh, R. E. and Petitjean, C. and Zehnder, A. and Breunlich, W. H. and Cargnelli, M. and Kammel, P. and Scrinzi, A. and Marton, J. and Zmeskal, J. and Reidy, J. J. and Woolverton, H. L. and Hartmann, F. J. and Adamczak, A. and Markushin, V. E. and Melezhik, V. S.},
	title = {Diffusion of muonic deuterium and hydrogen atoms},
	journal = {Phys. Rev. A},
	volume = {55},
	number = {1},
	pages = {214-229},
	year = {1997},
	month = {Jan},
	publisher = {American Physical Society},
	doi = {10.1103/PhysRevA.55.214},
	url = {https://link.aps.org/doi/10.1103/PhysRevA.55.214}
}

@article{Jensen2002,
	author = {Jensen, T. S. and Markushin, V. E.},
	title = {Collisional deexcitation of exotic hydrogen atoms in highly excited states},
	journal = {The European Physical Journal D - Atomic, Molecular, Optical and Plasma Physics},
	volume = {21},
	number = {3},
	pages = {261-270},
	year = {2002},
	issn = {1434-6079},
	doi = {10.1140/epjd/e2002-00207-y},
	url = {https://doi.org/10.1140/epjd/e2002-00207-y}
}

@article{Jeitler1995,
	author = {Jeitler, M. and Breunlich, W. H. and Cargnelli, M. and Kammel, P. and Marton, J. and N\"agele, N. and Pawlek, P. and Scrinzi, A. and Werner, J. and Zmeskal, J. and Bossy, H. and Daniel, H. and Hartmann, F. J. and Schmidt, G. and von Egidy, T. and Petitjean, C. and Bistirlich, J. and Crowe, K. M. and Justice, M. and Kurck, J. and Sherman, R. H. and Neumann, W. and Faifman, M. P.},
	title = {Epithermal effects in muon-catalyzed dt fusion: Comparison of experimental data with theoretical calculations},
	journal = {Phys. Rev. A},
	volume = {51},
	number = {4},
	pages = {2881-2898},
	year = {1995},
	month = {Apr},
	publisher = {American Physical Society},
	doi = {10.1103/PhysRevA.51.2881},
	url = {https://link.aps.org/doi/10.1103/PhysRevA.51.2881}
}

@article{Adamczak1996,
	author = {A. Adamczak and M. P. Faifman and L. I. Ponomarev and V. I. Korobov and V. S. Melezhik and R. T. Siegel and J. Woźniak},
	title = {Atlas of cross sections for scattering of muonic hydrogen atoms on hydrogen isotope molecules},
	journal = {Atomic Data and Nuclear Data Tables},
	volume = {62},
	number = {2},
	pages = {255--344},
	year = {1996},
	issn = {0092-640X},
	doi = {10.1006/adnd.1996.0006},
	url = {https://www.sciencedirect.com/science/article/pii/S0092640X96900066}
}

@article{Balin2011,
	author = {D. V. Balin and V. A. Ganzha and S. M. Kozlov and E. M. Maev and G. E. Petrov and M. A. Soroka and G. N. Schapkin and G. G. Semenchuk and V. A. Trofimov and A. A. Vasiliev and A. A. Vorobyov and N. I. Voropaev and C. Petitjean and B. Gartner and B. Lauss and J. Marton and J. Zmeskal and T. Case and K. M. Crowe and P. Kammel and F. J. Hartmann and M. P. Faifman},
	title = {High precision study of muon catalyzed fusion in D2 and HD gas},
	journal = {Physics of Particles and Nuclei},
	volume = {42},
	number = {2},
	pages = {185--214},
	year = {2011},
	issn = {1531-8559},
	doi = {10.1134/S106377961102002X},
	url = {https://doi.org/10.1134/S106377961102002X}
}

@article{Voropaev2001,
	author = {N. I. Voropaev and D. V. Balin and W. H. Breunlich and T. Case and K. M. Crowe and M. P. Faifman and B. Gartner and F. J. Hartmann and P. Kammel and B. Lauss and E. M. Maev and V. E. Markushin and C. Petitjean and G. E. Petrov and G. N. Schapkin and G. G. Semenchuk and A. A. Vorobyov and J. Zmeskal},
	title = {{$\mu$CF} Experiments in D2 and HD Gases – Final Results},
	journal = {Hyperfine Interactions},
	volume = {138},
	number = {1},
	pages = {331--341},
	year = {2001},
	issn = {1572-9540},
	doi = {10.1023/A:1020829018296},
	url = {https://doi.org/10.1023/A:1020829018296}
}

@article{Cohen1991_1,
	author = {James S. Cohen and Michael C. Struensee},
	title = {Improved adiabatic calculation of muonic-hydrogen-atom cross sections. I. Isotopic exchange and elastic scattering in asymmetric collisions},
	journal = {Phys. Rev. A},
	volume = {43},
	number = {7},
	pages = {3460--3473},
	year = {1991},
	publisher = {American Physical Society},
	doi = {10.1103/PhysRevA.43.3460},
	url = {https://link.aps.org/doi/10.1103/PhysRevA.43.3460}
}

@article{Cohen1991_2,
	author = {James S. Cohen},
	title = {Improved adiabatic calculation of muonic-hydrogen-atom cross sections. II. Hyperfine transitions and elastic scattering in symmetric collisions},
	journal = {Phys. Rev. A},
	volume = {43},
	number = {9},
	pages = {4668--4683},
	year = {1991},
	publisher = {American Physical Society},
	doi = {10.1103/PhysRevA.43.4668},
	url = {https://link.aps.org/doi/10.1103/PhysRevA.43.4668}
}

@article{Cohen1991_3,
	author = {James S. Cohen},
	title = {Improved adiabatic calculation of muonic-hydrogen-atom cross sections. III. Hyperfine transitions in asymmetric collisions},
	journal = {Phys. Rev. A},
	volume = {44},
	number = {5},
	pages = {2836--2845},
	year = {1991},
	publisher = {American Physical Society},
	doi = {10.1103/PhysRevA.44.2836},
	url = {https://link.aps.org/doi/10.1103/PhysRevA.44.2836}
}

@article{Cohen1986,
	author = {Cohen, James S.},
	title = {Thermalization of the muonic tritium atom in deuterium-tritium mixtures},
	journal = {Phys. Rev. A},
	volume = {34},
	number = {4},
	pages = {2719--2730},
	year = {1986},
	publisher = {American Physical Society},
	doi = {10.1103/PhysRevA.34.2719},
	url = {https://link.aps.org/doi/10.1103/PhysRevA.34.2719}
}

@article{Petitjean1992,
	author = {C. Petitjean},
	title = {Progress in muon catalyzed fusion},
	journal = {Nuclear Physics A},
	volume = {543},
	number = {1},
	pages = {79-97},
	year = {1992},
	issn = {0375-9474},
	doi = {10.1016/0375-9474(92)90412-D},
	url = {https://www.sciencedirect.com/science/article/pii/037594749290412D}
}

@article{Leon1962,
	author = {Melvin Leon and Hans Albrecht Bethe},
	title = {Negative meson absorption in liquid hydrogen},
	journal = {Phys. Rev.},
	volume = {127},
	number = {2},
	pages = {636-647},
	year = {1962},
	month = {Jul},
	doi = {10.1103/PhysRev.127.636},
	url = {https://doi.org/10.1103/PhysRev.127.636}
}

@article{Ponomarev1990,
	author = {Ponomarev, L. I.},
	title = {Muon catalysed fusion},
	journal = {Contemporary Physics},
	volume = {31},
	number = {4},
	pages = {219-245},
	year = {1990},
	month = {Jul},
	issn = {0010-7514},
	publisher = {Taylor \& Francis},
	doi = {10.1080/00107519008222019},
	url = {https://doi.org/10.1080/00107519008222019}
}

@article{Manshikov1987,
	author = {L. I. Man'shikov and L. I. Ponomarev and T. A. Strizh and M. P. Faïfman},
	title = {Resonant formation of dd$\mu$ muonic molecules},
	journal = {Sov. Phys. JETP},
	volume = {65},
	number = {4},
	pages = {656-663},
	year = {1987},
	month = {Apr},
	note = {Translated from Zh. Eksp. Teor. Fiz. 92, 1173-1187 (April 1987)}
}

@article{Manshikov1988,
	author = {L. I. Men'shikov and L. N. Somov and M. P. Faïfman},
	title = {Kinetics of muon catalysis in a deuterium-tritium mixture (quasistationary state)},
	journal = {Sov. Phys. JETP},
	volume = {67},
	number = {4},
	pages = {652-659},
	year = {1988},
	month = {Apr},
	note = {Translated from Zh. Eksp. Teor. Fiz. 94, 6-20 (April 1988)}
}

@article{Faifman1996,
	author = {Faifman, M. P. and Strizh, T. A. and Armour, E. A. G. and Harston, M. R.},
	title = {Quadrupole corrections to matrix elements of transitions in resonant reactions of muonic molecule formation},
	journal = {Hyperfine Interactions},
	volume = {101},
	number = {1},
	pages = {179-189},
	year = {1996},
	month = {Dec},
	issn = {1572-9540},
	doi = {10.1007/BF02227621},
	url = {https://doi.org/10.1007/BF02227621}
}

@article{Kamimura2023,
	author = {Kamimura, M. and Kino, Y. and Yamashita, T.},
	title = {Comprehensive study of muon-catalyzed nuclear reaction processes in the $dt\mu$ molecule},
	journal = {Physical Review C},
	volume = {107},
	number = {3},
	pages = {034607},
	year = {2023},
	publisher = {American Physical Society},
	doi = {10.1103/PhysRevC.107.034607},
	url = {https://doi.org/10.1103/PhysRevC.107.034607}
}

@article{Adamczak2009,
	author = {Adamczak, A. and Faifman, M. P.},
	title = {Monte Carlo simulations of the $\mu$CF processes kinetics in deuterium gas},
	journal = {The European Physical Journal D},
	volume = {51},
	number = {3},
	pages = {341--345},
	year = {2009},
	issn = {1434-6079},
	doi = {10.1140/epjd/e2008-00287-7},
	url = {https://doi.org/10.1140/epjd/e2008-00287-7}
}

@article{Ponomarev1976,
	author = {L. I. Ponomarev and M. P. Faifman},
	title = {Calculation of rates of formation of $\mu$-mesic hydrogen molecules},
	journal = {Soviet Physics JETP},
	volume = {44},
	number = {5},
	pages = {886--891},
	year = {1976},
	note = {[Zh. Eksp. Teor. Fiz. 71, 1689--1699 (1976)]}
}

@article{Breunlich1989,
	author = {Breunlich, W. H. and Kammel, P. and Cohen, J. S. and Leon, M.},
	title = {Muon-Catalyzed Fusion},
	journal = {Annual Review of Nuclear and Particle Science},
	volume = {39},
	pages = {311--356},
	year = {1989},
	issn = {1545-4134},
	doi = {10.1146/annurev.ns.39.120189.001523},
	url = {https://www.annualreviews.org/content/journals/10.1146/annurev.ns.39.120189.001523},
	publisher = {Annual Reviews}
}

@article{Agostinelli2003,
	author = {S. Agostinelli and J. Allison and K. Amako and J. Apostolakis and H. Araujo and P. Arce and M. Asai and D. Axen and S. Banerjee and G. Barrand and F. Behner and L. Bellagamba and J. Boudreau and L. Broglia and A. Brunengo and H. Burkhardt and S. Chauvie and J. Chuma and R. Chytracek and G. Cooperman and G. Cosmo and P. Degtyarenko and A. Dell'Acqua and G. Depaola and D. Dietrich and R. Enami and A. Feliciello and C. Ferguson and H. Fesefeldt and G. Folger and F. Foppiano and A. Forti and S. Garelli and S. Giani and R. Giannitrapani and D. Gibin and J.J. {Gómez Cadenas} and I. González and G. {Gracia Abril} and G. Greeniaus and W. Greiner and V. Grichine and A. Grossheim and S. Guatelli and P. Gumplinger and R. Hamatsu and K. Hashimoto and H. Hasui and A. Heikkinen and A. Howard and V. Ivanchenko and A. Johnson and F.W. Jones and J. Kallenbach and N. Kanaya and M. Kawabata and Y. Kawabata and M. Kawaguti and S. Kelner and P. Kent and A. Kimura and T. Kodama and R. Kokoulin and M. Kossov and H. Kurashige and E. Lamanna and T. Lampén and V. Lara and V. Lefebure and F. Lei and M. Liendl and W. Lockman and F. Longo and S. Magni and M. Maire and E. Medernach and K. Minamimoto and P. {Mora de Freitas} and Y. Morita and K. Murakami and M. Nagamatu and R. Nartallo and P. Nieminen and T. Nishimura and K. Ohtsubo and M. Okamura and S. O'Neale and Y. Oohata and K. Paech and J. Perl and A. Pfeiffer and M.G. Pia and F. Ranjard and A. Rybin and S. Sadilov and E. {Di Salvo} and G. Santin and T. Sasaki and N. Savvas and Y. Sawada and S. Scherer and S. Sei and V. Sirotenko and D. Smith and N. Starkov and H. Stoecker and J. Sulkimo and M. Takahata and S. Tanaka and E. Tcherniaev and E. {Safai Tehrani} and M. Tropeano and P. Truscott and H. Uno and L. Urban and P. Urban and M. Verderi and A. Walkden and W. Wander and H. Weber and J.P. Wellisch and T. Wenaus and D.C. Williams and D. Wright and T. Yamada and H. Yoshida and D. Zschiesche},
	title = {Geant4—a simulation toolkit},
	journal = {Nuclear Instruments and Methods in Physics Research Section A: Accelerators, Spectrometers, Detectors and Associated Equipment},
	volume = {506},
	number = {3},
	pages = {250-303},
	year = {2003},
	issn = {0168-9002},
	doi = {10.1016/S0168-9002(03)01368-8},
	url = {https://www.sciencedirect.com/science/article/pii/S0168900203013688}
}

@article{Faifman1992,
	author = {Faifman, M. P. and Ponomarev, L. I.},
	title = {Resonant formation of {$dt\mu$} mesic molecules in the triple {H$_2$+D$_2$+T$_2$} mixture},
	journal = {Zeitschrift für Physik C Particles and Fields},
	volume = {56},
	number = {1},
	pages = {S210--S214},
	year = {1992},
	issn = {1431-5858},
	doi = {10.1007/BF02426798},
	url = {https://doi.org/10.1007/BF02426798}
}

@article{FRANK1947,
  author  = {Frank, F. C.},
  title   = {Hypothetical Alternative Energy Sources for the ‘Second Meson’ Events},
  journal = {Nature},
  year    = {1947},
  month   = oct,
  volume  = {160},
  number  = {4068},
  pages   = {525--527},
  issn    = {1476-4687},
  doi     = {10.1038/160525a0},
  url     = {https://doi.org/10.1038/160525a0}
}

@article{Alvarez:1957un,
    author = "Alvarez, L. W. and others",
    title = "{Catalysis of nuclear reactions by mu mesons}",
    doi = "10.1103/PhysRev.105.1127",
    journal = "Phys. Rev.",
    volume = "105",
    pages = "1127--1128",
    year = "1957"
}

@article{Jackson:1957zza,
    author = "Jackson, John David",
    title = "{Catalysis of Nuclear Reactions between Hydrogen Isotopes by mu- Mesons}",
    doi = "10.1103/PhysRev.106.330",
    journal = "Phys. Rev.",
    volume = "106",
    pages = "330--339",
    year = "1957"
}

\end{document}